\documentclass[dvipsnames]{article}
\usepackage[portrait,margin=1in]{geometry}
\usepackage[utf8]{inputenc}
\usepackage{amsmath}
\usepackage{array}
\usepackage{longtable,tabu}
\usepackage{tikz}
\usepackage{tikz-cd}
\usepackage{amsthm}
\usepackage{amssymb}
\usepackage{bm}
\usepackage{algorithm}
\usepackage{algorithmic}
\usepackage{url}

\usetikzlibrary{calc}

\usepackage{hyperref}
\hypersetup{
	colorlinks=true,
	linkcolor=blue,
	filecolor=magenta,      
	urlcolor=cyan,
        citecolor=red
}

\usepackage[normalem]{ulem}

\usepackage{nicematrix}

\theoremstyle{plain}
\newtheorem{theorem}{Theorem}[section]
\newtheorem{lemma}[theorem]{Lemma}
\newtheorem{procedure}[theorem]{Procedure}
\newtheorem{proposition}[theorem]{Proposition}
\newtheorem{corollary}[theorem]{Corollary}

\newtheorem*{thm*}{Theorem}
\newtheorem*{lemma*}{Lemma}
\newtheorem*{prop*}{Proposition}
\newtheorem*{cor*}{Corollary}
\newtheorem*{conj*}{Conjecture}

\theoremstyle{definition}
\newtheorem{definition}[theorem]{Definition}
\newtheorem{example}[theorem]{Example}
\newtheorem{problem}{Problem}

\newtheorem{remark}[theorem]{Remark}

\newcommand{\model}{\mathcal{L}}
\newcommand{\discrep}{\mathrm{discrep}}

\DeclareMathOperator{\Jac}{Jac}

\title{Adding inputs and outputs to achieve parameter identifiability in linear compartmental models}
\author{Luis David Garcia Puente, Elizabeth Gross, Nicolette Meshkat, Anne Shiu}
\date{\today}

\PassOptionsToPackage{dvipsnames}{xcolor}

\begin{document}

\maketitle

\begin{abstract}
Linear compartmental models are used heavily in many application areas, including pharmacology, cell biology, and ecology; and they typically involve many parameters.  
In a typical setup, there are known inputs (controls) and outputs (measured variables), but the other state variables are unknown.  Sometimes 
the resulting model is structurally identifiable, which means that the parameter values can be determined (up to a finite set) from experimental data, but sometimes the model is unidentifiable, where one or more parameters can take on an infinite number of values yet yield the same input-output data.  One approach to handling an unidentifiable model is to add inputs and/or outputs to make the model structurally identifiable.  However, there is no general theory or procedure for determining which inputs and outputs to add.
Accordingly,
we propose algorithms for accomplishing this task.
One of these algorithms uses computational algebra and matroid theory to determine the dependent sets of unidentifiable parameters so that these parameters can be made identifiable in an efficient way. 
Along the way, we prove that it is sufficient to identify a subset of edge parameters in order to identify all parameters (both edge parameters and leak parameters). 
Our proofs rely on recent results on the input-output equations of linear compartmental models.
    
   \vspace{.1in}

 \vspace{.1in}

\end{abstract}
\section{Introduction}






The structural identifiability problem asks the following question:
for a given ODE model with known outputs,
which of the parameters can be inferred from experimental data?  If all parameters can be determined up to a finite set, we say the model is (locally) {\em structurally identifiable}.  However, if one or more parameters can take on an infinite number of values, yet yield the same input-output data, the model is said to be {\em unidentifiable}.  A common problem in mathematical modeling is what to do with a model that is unidentifiable.  

A recent review article examined recent approaches to 
this problem for compartmental models arising in epidemiology~\cite[Table~1]{meshkat2025structural}.
To describe some of these approaches, let us describe some background.  
Using differential algebra, 
the identifiability problem becomes a question of injectivity of a map called the coefficient map.  One can think of unidentifiability as an issue of too many unknown parameters in too few coefficients, resulting in an underdetermined system with too many variables in too few equations. Thus, to achieve identifiability, we can either decrease the number of unknown quantities (e.g., parameters) or increase the number of known quantities (e.g., coefficients); such operations are shown in Tables~\ref{tab:decrease}--\ref{tab:increase} together with references to instances when these operations were used. Alternatively, we can reparametrize the model using identifiable functions of parameters (i.e., identifiable combinations~\cite{meshkat2018algebraic,meshkat2014identifiable}); see Table~\ref{tab:reparametrize}. 

\begin{table} [ht]
    \centering
\begin{tabular} {c | c | c}
Operation & Description & Reference\\
\hline
\hline
     Remove parameters & Set edges or leaks to zero in model &~\cite{MSE} \\
     Fix parameter values & Set edges or leaks to known constants in model &~\cite{dankwa2022structural}
\end{tabular}
    \caption{Decrease the number of unknown quantities}
    \label{tab:decrease}
\end{table}

\begin{table} [ht]
    \centering
\begin{tabular} {c | c | c}
Operation & Description & Reference\\
\hline
\hline
     Add initial conditions & Add $x(0)=x_0$ to model &~\cite{chowell2023structural} \\
     Add inputs or outputs & Add $u_i(t)$ or $y_j(t)=x_j(t)$ to model &~\cite{MSE}
\end{tabular}
    \caption{Increase the number of known quantities}
    \label{tab:increase}
\end{table}

\begin{table} [htb]
    \centering
\begin{tabular} {c | c | c}
Operation & Description & Reference\\
\hline
\hline
     Reparametrize &  Rewrite model as $X(t)=h(x(t),p)$  &~\cite{meshkat2014identifiable}
\end{tabular}
\caption{Reparametrize model}
\label{tab:reparametrize}
\end{table}

Closely related to this circle of ideas is the following well-known problem~\cite{anguelova2012minimal,joubert}:
\begin{problem}[Minimal output sets]
\label{prob:min-out-set}
    Given a model with no outputs, determine all minimal sets of outputs that, when added to the model, make it identifiable.
\end{problem}

In applications, however, we may be interested in a variant of Problem~\ref{prob:min-out-set}.  For instance, one or more outputs may already be specified (some component of a system may be easily measured, for instance).  Additionally, we may wish to add both inputs and outputs (which may be suitable in some situations), rather than just outputs.  Finally, it might be enough to obtain just one minimal set of outputs, rather than all of them -- or even a non-minimal set.  Accordingly, our aim is to address the following problem:


\begin{problem}[Adding inputs and outputs]
    \label{problem:main}
    Given an unidentifiable model, determine a set of inputs and a set of outputs to add to the model to make it identifiable.
\end{problem}

Specifically, we focus on Problem~\ref{problem:main} in a special case, that of linear compartmental models.  (Notably, however, results concerning Problem~\ref{prob:min-out-set} in the work
of Anguelova {\em et al.}~\cite{anguelova2012minimal} and 
Joubert {\em et al.}~\cite{joubert2018determining} 
allow for nonlinear models.) 
Linear compartmental models (and, more broadly, compartmental models) 
are widely used 
in many applications, such as pharmacology, cell biology, toxicology, ecology, and other areas~\cite{ballif, 6-compartment, dankwa2022structural, delbary2016compartmental, godfrey, massonis2021structural}. 
These models are formed by linear ODEs, and therefore can be defined by an underlying directed graph together with specified locations of inputs (controls), outputs (measured variables), and leaks.  
There are two types of parameters: leak parameters and edge parameters.


\subsection{Overview of main results}

The basic idea behind our solutions to Problem~\ref{problem:main} is to add inputs and/or outputs in order to make certain (unidentifiable) edge parameters identifiable.  
The reader might wonder, however, about the other parameters: the leak parameters.  
In fact, they are automatically resolved, and eventually the model will become identifiable.  This is due to the following result: 
{\em If every edge parameter is identifiable, then so is every leak parameter}
(see Corollary~\ref{cor:leaks-for-free}).

We use two approaches to identifying edge parameters.  The first is to add 
 inputs and/or outputs along a path from some input compartment, in order to make one or more edge parameters along this path identifiable (see 
Proposition~\ref{proposition:path} and 
Algorithm~\ref{alg:addinout}).  The second approach is to transform an unidentifiable edge $i \to j$ into an identifiable one by adding an input at $i$ and an output at $j$ (see Proposition~\ref{prop:in-to-out} and Algorithms~\ref{alg:naive}--\ref{alg:onestep-matroid}).  

As for which unidentifiable edges to target (and in what order), this can be done naively (target all unidentifiable edges; see Algorithm~\ref{alg:naive}) or sequentially (check each time whether the entire model becomes identifiable; see Algorithm~\ref{alg:updatednaive}).  Alternatively, we 
can choose the edges by considering algebraic dependency relationships among the unidentifiable parameters, using {\em linear matroids} (see Algorithm~\ref{alg:onestep-matroid}). 
 The basic matroid theory in this context was developed by Meshkat, Rosen, and Sullivant~\cite{meshkat2018algebraic};  and here we integrate their theory into a procedure for achieving identifiability (in Algorithm~\ref{alg:onestep-matroid}). Matroids have also been used in other applications, such as in determining the steady-state invariants of chemical reaction networks~\cite{maclean2015parameter}.

Returning to the topic of unidentifiable edges, it is natural to ask how many we must identify before the model becomes identifiable.  Using the language of matroids, the answer is bounded above by the rank of a certain matroid associated to a model.  Moreover, this rank is equal to the model's {\em discrepancy}, a concept we introduce to measure ``how unidentifiable'' a model is (see Definition~\ref{def:discrepancy}, Lemma~\ref{lem:formula-discrep}, and Proposition~\ref{prop:num-of-edges}).  Adding inputs and outputs can only decrease a model's discrepancy (Proposition~\ref{prop:discrepancy}), and models with discrepancy $0$ are precisely the models that are identifiable (Proposition~\ref{prop:discrep-0}).

\subsection{Relation to literature}

To our knowledge, we are the first to consider Problem~\ref{problem:main} in the context of linear compartmental models.  
Nevertheless, for certain classes of linear compartmental models -- notably, bidirectional tree models~\cite{BGMSS}, identifiable path and cycle models~\cite{BM-2022}, and cycle models~\cite{cycle-cat} -- recent results 
yield some answers to this problem.
Our examples will therefore come from other classes of linear compartmental models.  

To say more about the examples in our work: some of them come from 
an extensive database of small linear compartmental models 
that
Norton constructed~\cite{norton1982investigation}.  Notably, one of the focuses of Norton's database was to compute the minimal output sets (Problem~\ref{prob:min-out-set}) for these models.

The organization of this paper is as follows.  In Section~\ref{section:background}, we provide a background on linear compartmental models, input-output equations, and identifiability.  
In Section~\ref{section:matroids}, we connect the ideas of identifiability and linear matroids.   Section~\ref{section:approach} presents the theory behind our approaches 
to 
transforming an unidentifiable model into one that is identifiable.  
In Sections~\ref{section:algorithms} and~\ref{section:onestep}, we present our algorithms.  We end with a discussion in Section~\ref{sec:discussion}.

\section{Background} \label{section:background} 
This section recalls basic definitions and results pertaining to linear compartmental models (Section~\ref{sec:compartment}), their input-output equations (Section~\ref{sec:i-o}), and identifiability of models and parameters (Sections~\ref{sec:iden-model}--\ref{sec:identif-param}).

\subsection{Linear compartmental models} \label{sec:compartment}
A {\em linear compartmental model} $\model=(G,In,Out,Leak)$ consists of a directed graph $G=(V,E)$, together with 
three subsets of the vertices
$In, Out, Leak \subseteq V$.
Each vertex $i \in V$ is a
{\em compartment} in the model, and the sets $In$, $Out$, and $Leak$ represent the
sets of {\em input} compartments, {\em output} compartments, and {\em leak} compartments,
respectively.
An edge $j \rightarrow i$ of $G$ denotes 
a direct flow of material from compartment $j$ to
compartment $i$, and we associate to the edge 
an independent parameter $a_{ij}$ representing the rate of flow.  
Additionally, each leak $i \in Leak$ has an associated independent
parameter $a_{0i}$, the rate of flow leaving the system from compartment $i$.

The \textit{compartmental matrix} arising from a linear compartmental model 
$\model=(G,In,Out,Leak)$ is the  $n \times n$ matrix $A$, where $n$ is the number of compartments, defined in the following way:
\[
  A_{ij} = \left\{ 
  \begin{array}{l l l}
    -a_{0i}-\sum_{k: i \rightarrow k \in E}{a_{ki}} & \quad \text{if $i=j$ and } i \in Leak\\
        -\sum_{k: i \rightarrow k \in E}{a_{ki}} & \quad \text{if $i=j$ and } i \notin Leak\\
    a_{ij} & \quad \text{if $j\rightarrow{i}$ is an edge of $G$}\\
    0 & \quad \text{otherwise}\\
  \end{array} \right.
\]

\begin{remark}
 When there are no leaks, the compartmental matrix $A$ is the same as the negative Laplacian matrix associated to the graph.  If there are leak terms, then the compartmental matrix $A(G)$ can be described as the negative Laplacian matrix minus a diagonal matrix of leak parameters.     
\end{remark}
 
  We use the compartmental matrix to define the following system of linear ODEs, with inputs and outputs, associated to a linear compartmental model $\model=(G,In,Out,Leak)$:
  \begin{equation} \label{eq:main}
\dot{x}(t)=Ax(t)+u(t)~,  \quad \quad y_i(t)=x_i(t)  \mbox{ for } i \in Out~,
\end{equation}
 where $u_{i}(t) \equiv 0$ for $i \notin In$.
 The coordinate functions $x_{i}(t)$ are the state variables, the 
 functions $y_{i}(t)$ are the output variables, and the nonzero functions $u_{i}(t)$ are
 the inputs. 

In figures, we indicate output compartments by this symbol: 

\begin{tikzpicture}[scale=0.7]
 	\draw (4.66,-.49) circle (0.05);	
	 \draw[-] (5, -.15) -- (4.7, -.45);	
\end{tikzpicture} .  
Also, input compartments are indicated by ``in'', and a leak in compartment-$i$ is indicated by an edge with label $a_{0i}$.

\begin{figure}[!htp] 
    \centering
\begin{tikzpicture}[scale=.9]
 	\draw (0,0) circle (0.3);
 	\draw (2,0) circle (0.3);
    	\node[] at (0, 0) {1};
    	\node[] at (2, 0) {2};
	 \draw[->] (0.35, .1) -- (1.65, .1);
	 \draw[<-] (0.35, -.1) -- (1.65, -.1);
	 
   	 \node[] at (1, 0.35) {$a_{21}$};
   	 \node[] at (1,-.35) {$a_{12}$};
	\draw (2.69,.69) circle (0.07);	
	 \draw[-] (2.65, .65 ) -- (2.22, .22);
	 \draw[->] (-.65, .65) -- (-.25, .25);	
   	 \node[] at (-.8,.8) {in};
	 \draw[->] (0,-.3) -- (0, -.9);	
   	 \node[] at (0.35, -.7) {$a_{01}$};
\draw (-1.4,-1.2) rectangle (3, 1.3);
    	

\end{tikzpicture}
    \caption{Linear compartmental model described in Example~\ref{example:continuing}.
    \label{figure:firstexample}}
\end{figure}
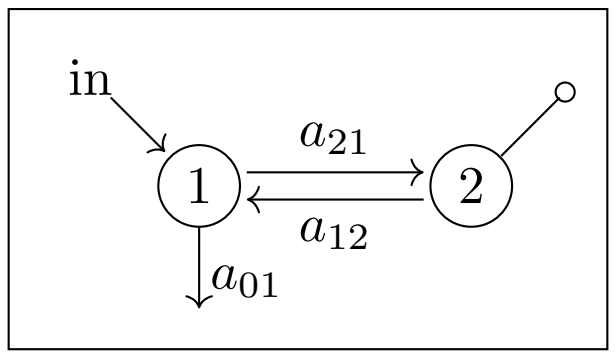

\begin{example}[$2$-compartment model] \label{example:continuing} 
For the linear compartmental model
$\model=(G,In,Out,Leak)$
shown in Figure~\ref{figure:firstexample}, 
the graph $G$ is the graph $1 \rightleftarrows 2$, and
we have $In=\{1\}$, $Out=\{2\}$, and $Leak=\{1\}$.  The ODEs~\eqref{eq:main} are as follows:
{\small
\begin{align} \label{eq:A-ex}
\begin{pmatrix}
\dot{x}_1 \\
\dot{x}_2 
\end{pmatrix} 
&~=~
\begin{pmatrix}
- a_{01} - a_{21} & a_{12} \\
a_{21} & -a_{12}
\end{pmatrix}
\begin{pmatrix}
x_1 \\
x_2
\end{pmatrix} +
\begin{pmatrix}
u_1 \\
0
\end{pmatrix}
~=~
\begin{pmatrix}
(- a_{01} - a_{21})x_1+ a_{12}x_2+u_1 \\
a_{21}x_1 -a_{12}x_2
\end{pmatrix}
~,
\end{align}
}
with 
output equation $y_2=x_2$. 
\end{example}

\begin{definition}[Strongly connected] \label{def:graph}
~   
    \begin{enumerate}
        \item Let $G$ be a directed graph.  
A \textit{path} from vertex $i_{0}$ to vertex $i_{k}$ in  $G$ is a sequence of 
vertices $i_{0},i_{1}, i_{2}, \ldots, i_{k}$
such that $i_{j} \to i_{j+1}$ is an edge of $G$ for all $j = 0,1, \ldots, k-1$.
The graph $G$ is \textit{strongly connected} if, given any two vertices $v$ and $w$, there exists a path from $v$ to $w$.
        \item A linear compartmental model
$(G,In,Out,Leak)$ is {\em strongly connected} if $G$ is strongly connected.
    \end{enumerate}

\end{definition}

\begin{figure}[!hbtp]
\centering
 \begin{tikzpicture}[scale=0.65,
    >=Stealth,
    vertex/.style={
        circle,
        draw,
        thick,
        minimum size=0.8cm,
        inner sep=0pt,
        font=\Large
    },
    edge/.style={
        ->,
        thick
    },
    leak/.style={
        ->,
        thick
    }
]

\begin{scope}[xshift=-5.1cm]

\node[vertex] (R1) at (0,3.6) {1};
\node[vertex] (R2) at (-3,0) {2};
\node[vertex] (R3) at (3,0) {3};

\coordinate (Rspecial) at (1.35,5.0);
\draw[thick] (R1.north east) -- (Rspecial);
\draw[thick,fill=white]
    (Rspecial) circle[radius=0.12];

\node (Rin) at (-1.55,5.05) {in};
\draw[edge] (Rin) -- (R1.north west);

\draw[edge]
    ([xshift=-5pt]R1.south west)
    --
    node[left,xshift=-4pt] {$a_{21}$}
    ([xshift=5pt]R2.north east);

\draw[edge]
    ([yshift=5pt]R2.east)
    --
    node[above] {$a_{32}$}
    ([yshift=5pt]R3.west);

\draw[edge]
    ([yshift=-8pt]R3.west)
    --
    node[below] {$a_{23}$}
    ([yshift=-8pt]R2.east);

\draw[edge]
    (R3.north west)
    --
    node[right=5pt] {$a_{13}$}
    (R1.south east);

\draw[leak]
    (R1.east)
    --
    node[below] {$a_{01}$}
    ++(1.25,0);

\draw[leak]
    (R2.south)
    --
    node[right=4pt] {$a_{02}$}
    ++(0,-1.25);

\draw[thick]
    (-4.25,-2.0) rectangle (4.25,5.85);

\end{scope}

\begin{scope}[xshift=5.1cm]

\node[vertex] (R1) at (0,3.6) {1};
\node[vertex] (R2) at (-3,0) {2};
\node[vertex] (R3) at (3,0) {3};

\coordinate (Rspecial) at (1.35,5.0);
\draw[thick] (R1.north east) -- (Rspecial);
\draw[thick,fill=white]
    (Rspecial) circle[radius=0.12];

\coordinate (Rspecial) at (-5,0.0);
\draw[thick] (R2) -- (Rspecial);
\draw[thick,fill=white]
    (Rspecial) circle[radius=0.12];    

\node (Rin) at (-1.55,5.05) {in};
\draw[edge] (Rin) -- (R1.north west);

\draw[edge, very thick, color=Emerald]
    ([xshift=-5pt]R1.south west)
    --
    node[left,xshift=-4pt] {$a_{21}$}
    ([xshift=5pt]R2.north east);

\draw[edge, very thick, color=Emerald]
    ([yshift=5pt]R2.east)
    --
    node[above] {$a_{32}$}
    ([yshift=5pt]R3.west);

\draw[edge, very thick, color=Emerald]
    ([yshift=-8pt]R3.west)
    --
    node[below] {$a_{23}$}
    ([yshift=-8pt]R2.east);

\draw[edge, very thick, color=Emerald]
    (R3.north west)
    --
    node[right=5pt] {$a_{13}$}
    (R1.south east);

\draw[leak, very thick, color=Emerald]
    (R1.east)
    --
    node[below] {$a_{01}$}
    ++(1.25,0);

\draw[leak, very thick, color=Emerald]
    (R2.south)
    --
    node[right=4pt] {$a_{02}$}
    ++(0,-1.25);

\draw[thick]
    (-5.35,-2.0) rectangle (4.35,5.85);

\end{scope}

\end{tikzpicture}
   \caption{
   Two linear compartmental models: 
   the one on the left we call Model \#14, and shown on the right is Model \#14 with an additional output in compartment 2.  Thick arrows (shown in color) indicate parameters that are {\em generically globally identifiable}; this concept is defined later (see Definition~\ref{def:identifiable-function}). \label{figure:model14}}
\end{figure}
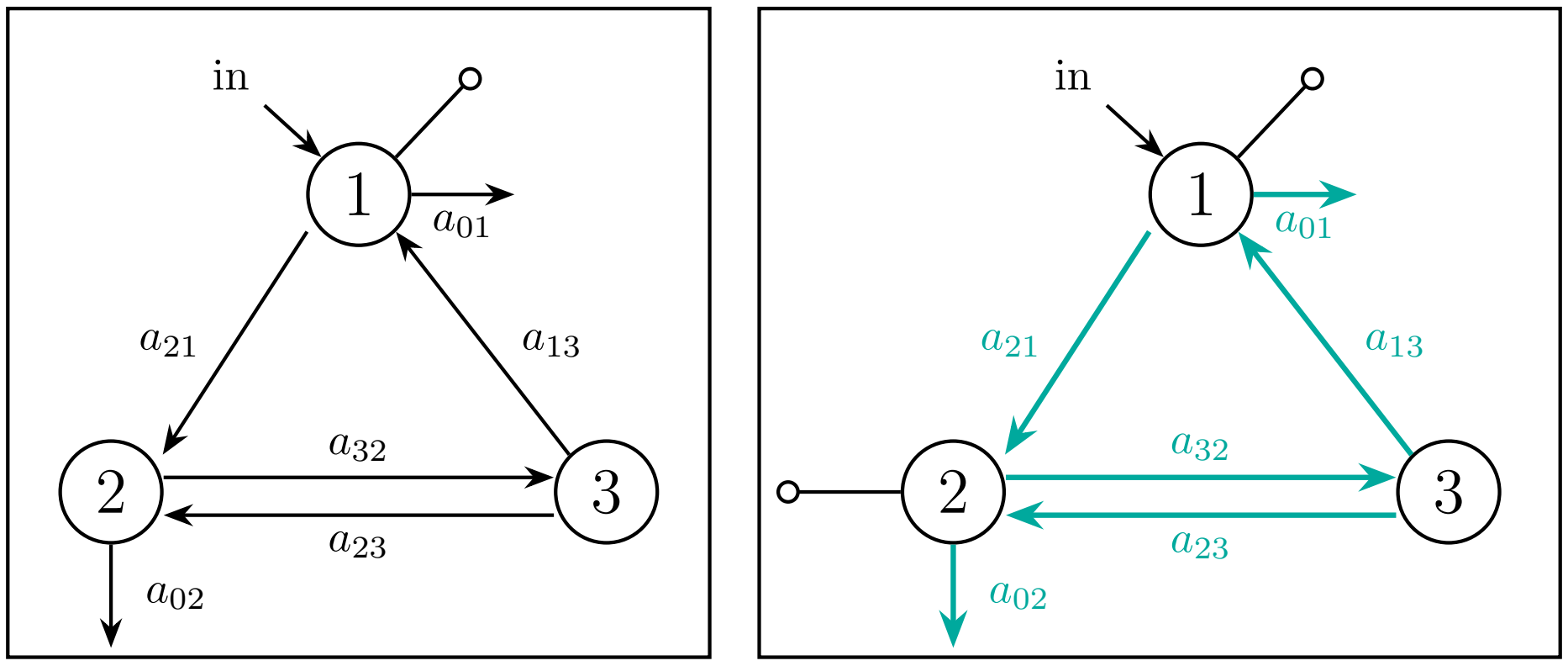

\begin{example}
    The model in Figure~\ref{figure:firstexample} and
    the two models in
    Figure~\ref{figure:model14} are strongly connected.
\end{example}

We end this subsection by defining, as in~\cite{mammmillary-model}, an index set for the set of parameters of a linear compartmental model $\model=(G,In,Out,Leak)$, where $G=(V,E)$:
        \begin{align} \label{eq:index-set-param}
        \mathcal{P}_{\model}
        ~:=~
        \{(j,i) \mid (j,i) \in E\} ~\cup~ \{(j,0) \mid j \in {Leak}\}~.
        \end{align}
We have $(q,p) \in \mathcal{P}_{\model}$ if and only if $a_{pq}$ is a parameter of $\model$. 

\subsection{Input-output equations} \label{sec:i-o}
Given a linear compartmental model $\mathcal{L}$, an {\em input-output equation} is an equation that holds along solutions of~\eqref{eq:main} and depends only on the input variables, the output
variables, their derivatives, and the parameters.
For general (nonlinear) models, input-output equations can be found through differential algebra~\cite{DAISY,Ljung,Ollivier}. 
However, for linear models, these input-output equations can be found easily, for instance, by using the Transfer Function approach~\cite{Bellman}.  Another approach, which comes from applying Cramer's Rule, yields the following formula for input-output equations, which is due to 
Meshkat, Sullivant, and Eisenberg~\cite[Theorem~2]{MSE} 
(see also~\cite[Proposition~2.3 and Remark~2.7]{GHMS}).

\begin{proposition}[Input-output equations formula~\cite{MSE}]
    \label{proposition:ioscc}
Assume that 
$\model =(G,In,Out,Leak)$ is a linear compartmental model with $n$ compartments and at least one input. 
For $i \in Out$, the following equation is an input-output equation of $\model$, where $A$ is the compartmental matrix:
\begin{equation}\label{eq:io-det}
    \det(\partial I-A)y_{i} ~=~ \sum_{j\in In}(-1)^{i+j}\det((\partial I-A)^{j,i})u_{j}~.
\end{equation}
Here, $\partial I$ is the $n \times n$ diagonal matrix in which every diagonal entry is the differential operator $\frac{d}{dt}$.  Also, $(\partial I-A)^{j,i}$ is the matrix obtained from $(\partial I-A)$ by removing row-$j$ and column-$i$.
\end{proposition}

\begin{example} [$2$-compartment model, Example~\ref{example:continuing} continued]\label{ex:ioeq}
Recall that, for the model $\model=(G,In,Out,Leak)$
in Figure~\ref{figure:firstexample}, we have $In=\{1\}$ and $Out=\{2\}$. 
The resulting input-output equation~\eqref{eq:io-det} is as follows: 
  
{\small
\begin{align*} 
\det
\begin{pmatrix}
\partial + a_{01} + a_{21} & - a_{12} \\
-a_{21} & \partial + a_{12}
\end{pmatrix}
y_2
~=~
(-1)^3
\det
\begin{pmatrix}
-a_{21}
\end{pmatrix}~
u_1~,
\end{align*}
}
which simplifies to the following equation:
\begin{align} \label{eq:i-o-running-ex} 
	\ddot{y}_2+(a_{01}+a_{21}+a_{12})\dot{y}_2+(a_{01}a_{12})y_2 ~=~ a_{21}u_1~.
\end{align}
\end{example}

To state the next result, we need some auxiliary graphs arising from a linear compartmental model $\model = (G,In,Out,Leak)$~\cite{BGMSS,singularlocus}:
\begin{itemize}
    \item 
The \textit{leak-augmented graph}, denoted by $\widetilde{G}$, 
is obtained from $G$ by adding (1) a new node, labeled by $0$ and called the \textit{leak node}, and 
(2) for every $j \in Leak$, an edge $j \to 0$ with label $a_{0j}$.

\item 
The graph $\widetilde{G}^*_i$ (where $i$ is some compartment) is obtained from $\widetilde{G}$ by removing all outgoing edges from node $i$.

\end{itemize}

Next, 
a \textit{spanning incoming forest} of a (directed) graph is a spanning subgraph in which the underlying undirected graph is a forest (that is, has no cycles) and each node has at most one outgoing edge.  Here, ``spanning''
means that every vertex of the graph is included in the forest (isolated vertices are allowed).
We define some sets of spanning incoming forests of a graph $H$, as follows:
\begin{itemize}
	\item  $\mathcal{F}_{j} \left( H \right)$ is the set of all spanning incoming  forests of $H$ with exactly $j$ edges. 
	\item  $ \mathcal{F}_j^{k, \ell } ( H )$ is the set of all spanning incoming forests of $H$ with exactly $j$ edges, such that there exists a connected component (of the underlying undirected graph) that contains both of the vertices $k$ and $\ell$. 
\end{itemize}

The next result, which is due to Bortner {\em et al.}~\cite[Theorem~3.1]{BGMSS}, is a combinatorial formula (in terms of spanning incoming forests) for the coefficients of input-output equations\footnote{The version we state fixes a sign error in~\cite[Theorem~3.1]{BGMSS}, as explained in~\cite[Remark 2.13]{mammmillary-model}.}.

\begin{proposition}[Coefficients of input-output equations~\cite{BGMSS}] 
\label{prop:coeff-formula}
Assume that 
$\model =(G,In,Out,Leak)$ is a linear compartmental model with $n$ compartments and at least one input. 
Write the input-output equation~\eqref{eq:io-det} (for some $i \in Out$) as follows:
 	\begin{align}
    \label{eq:eq:i-o-c-and-d}
	 y_i^{(n)} + c_{n-1}  y_i^{(n-1)} + \dots  + c_1 y_i' + c_0 y_i ~=~ 
		 \sum_{j\in In} (d_{j,n-1}u_j^{n-1}+\dots+d_{j1}u^{(1)}_j+d_{j0}u_j)
                ~.
	\end{align}
	The coefficients of the input-output equation~\eqref{eq:eq:i-o-c-and-d} are given by:
    \begin{align*}
	c_k ~=~
			 \sum_{F \in \mathcal{F}_{n-k}( \widetilde G)} \pi_F \quad  
             \quad \text{and} 
             \quad \quad 
	d_{j,k} ~=~ 
			 \sum_{F \in \mathcal{F}^{ji}_{n-k-1}( \widetilde G^*_i)} \pi_F ~,   
\end{align*}
for all $k=0,1,\dots,n-1$ and $j \in In$.
\end{proposition}

\begin{example} [$2$-compartment model, Example~\ref{ex:ioeq} continued]\label{ex:forest}
We revisit the model $\model=(G,In,Out,Leak)$
in Figure~\ref{figure:firstexample}. 
The leak-augmented graph $\widetilde{G}$ is $0 \xleftarrow{a_{01}} 1  \underset{a_{12}}{\overset{a_{21}}{\rightleftarrows} } 2$.  Each of the three one-edge spanning subgraphs of $G$ is a spanning incoming forest, and there is a unique two-edge spanning incoming forest, namely, the graph $0 \xleftarrow{a_{01}} 1 \xleftarrow{a_{12}} 2$.  Also, $\widetilde{G}$ has no three-edge spanning incoming forests.  Thus, by Proposition~\ref{prop:coeff-formula}, we obtain the following coefficients on the left-hand side of the input-output equation, as in~\eqref{eq:eq:i-o-c-and-d}: $c_0=0$, $c_1=a_{01}+a_{21}+a_{12}$, and $c_2=a_{01}a_{12}$.  This recovers what we saw earlier, in~\eqref{eq:i-o-running-ex}.
\end{example}

\begin{example}[Model~\#14] \label{ex:model-14} 
Consider the model $\model = (G, In, Out, Leak)$ shown on the left-hand side of Figure~\ref{figure:model14}.  This model, which we call ``Model~\#14'' following Norton\footnote{Norton's ``Model~14'' encompasses several models, one for each possible nonempty set of leaks~\cite[Tables~1--2]{norton1982investigation}, while for simplicity here we consider just one set of leaks for this model.}~\cite[Figure~1]{norton1982investigation}, has $In=Out=\{1\}$ and $Leak=\{1,2\}$.  
It is straightforward to apply Proposition~\ref{prop:coeff-formula} to obtain the following coefficients of the input-output equation~\eqref{eq:eq:i-o-c-and-d}:
\begin{align*} 
c_1 ~&=~ a_{01} a_{02} a_{13} + a_{02} a_{13} a_{21} + a_{01} a_{02} a_{23} + a_{02} a_{21} a_{23} + a_{01} a_{13} a_{32} \\
c_2 ~&=~ a_{01} a_{02} + a_{01} a_{13} + a_{02} a_{13} + a_{02} a_{21} + a_{13} a_{21} + a_{01} a_{23} + a_{02} a_{23} + 
 a_{21} a_{23} + a_{01} a_{32} + a_{13} a_{32} +  a_{21} a_{32} \\
 c_3 ~&=~ a_{01} + a_{02} + a_{13} + a_{21} + a_{23} + a_{32} \\
d_{1,0} ~&=~   a_{02} a_{13} + a_{02} a_{23} + a_{13} a_{32} \\
d_{1,1} ~&=~ a_{02} + a_{13} + a_{23} + a_{32} \\
d_{1,2} ~&=~ 1~
\end{align*}
\end{example}

Before proceeding to the next subsection, we recall a graph-theoretic result~\cite[Proposition~1.7.1]{bangjensen2008digraphs}.

\begin{lemma}[Directed-tree subgraph] \label{lemma:incomingtree}
Let $G$ be a directed graph, and let $i$ be a vertex of $G$.  
If $G$ is strongly connected, then there exists an acyclic subgraph $H$ of $G$ such that the following hold:
    \begin{enumerate}
        \item for every vertex $v$ of $H$, there is a directed path in $H$ from $v$ to $i$, and
        \item the underlying undirected graph of $H$ is a spanning tree of the underlying undirected graph of $G$.
    \end{enumerate}
\end{lemma}

\subsection{Identifiability of models} \label{sec:iden-model}
Identifiability concerns the following question: From experimentally obtained input-output data, is it possible to infer the values of all (or some) model parameters?  Our focus here is on {\em structural identifiability}, which means that we assume perfect (noiseless) data.  Furthermore, we are interested in {\em generic local identifiability}, 
which asks whether we can infer parameter values, up to a finite set, when these parameters are taken to be generic, and also the input rates and initial conditions are assumed to be generic.

This concept of generic local identifiability, in the case of strongly connected models with at least one input, is equivalent to Definition~\ref{definition:identify} below, which assesses identifiability using coefficient maps.  This equivalence is due to Ovchinnikov, Pogudin, and Thompson~\cite[Main Result~3]{OPT}.

\begin{definition}[Coefficient map] \label{def:coeff-nao}
For a
linear compartmental model $\model=(G, In, Out, Leak)$ with at least one input, 
let $c$ denote the vector of all nonzero and nonmonic coefficient functions of
all the linear input-output equations~\eqref{eq:io-det} for each $i \in Out$.  The resulting map
$c:  \mathbb{R}^{|E| + |Leak|}  \rightarrow \mathbb{R}^{k}$,
where $k$ is the total number of such coefficients, is the \textit{coefficient map} of $\model$. 
\end{definition}

\begin{remark} \label{rem:monic-coeff}
According to Definition~\ref{def:coeff-nao}, the coefficient map $c$ consists of all the \emph{nonzero} and \emph{nonmonic} coefficient functions.  However, parsimony is the sole  objective of this exclusion. Indeed, all conclusions about identifiability in this work still hold if constant functions (including zero functions) are allowed in the vector $c$, and in some situations (specifically, in Proposition~\ref{prop:jacobian-operation} below), allowing such functions is helpful.  
\end{remark}

\begin{definition}[Identifiable model]\label{definition:identify}
Let $\model=(G, In, Out, Leak)$ be a strongly connected, linear compartmental model with at least one input.
Let $c:  \mathbb{R}^{|E| + |Leak|}  \rightarrow \mathbb{R}^{k}$
be the
coefficient map. 
The model $\model$ is: 
\begin{itemize}
	\item{\textit{globally identifiable} if $c$ is a one-to-one function, and is \textit{generically globally identifiable} if $c$ is one-to-one
    outside a measure-zero
    subset of $\mathbb{R}^{|E| + |Leak|}$.}
	\item{\textit{locally identifiable} if around every point in $\mathbb{R}^{|E| + |Leak|}$, there is 
    a neighborhood on which
    $c$ is one-to-one; and is \textit{generically locally identifiable} if local identifiability holds everywhere in $\mathbb{R}^{|E| + |Leak|}$, except possibly on a set of measure zero.}
\item{\textit{unidentifiable} if $c$ is infinite-to-one.}
\end{itemize}
\end{definition}


%

\begin{remark}[Software for identifiability]
Several software programs are available for performing identifiability analyses~\cite{DAISY,julia-software,sian}.  We also direct the reader to recent tutorials~\cite{alsammani2026tutorial,tutorial-identifiability-julia, beginner-guide}.
\end{remark}

The next result, which is~\cite[Proposition 3.3]{MSE}, restates local identifiability in terms of the Jacobian matrix of the coefficient map $c:  \mathbb{R}^{|E| + |Leak|}  \rightarrow \mathbb{R}^{k}$:
     \[
{\rm Jac}(c)
~=~
\left(
\frac{\partial c_i}{\partial a_{j\ell}}\right)_
{
1 \le i \le k,\, (\ell, j) \in \mathcal P_{\mathcal L}}
~,
\]
where we recall that $\mathcal P_{\mathcal L}$, as defined in~\eqref{eq:index-set-param}, is an index set for the parameters of the model $\model$.

\begin{lemma}[Model identifiability and the Jacobian matrix] \label{lemma:rkjac}Let $\model = (G, In, Out, Leak)$ be a strongly connected, linear compartment model  with at least one input. Let $c:  \mathbb{R}^{|E| + |Leak|}  \rightarrow \mathbb{R}^{k}$ be the coefficient map.  Then $\model$ is generically locally identifiable if and only if the rank of 
${\rm Jac}(c)$, 
when evaluated at a generic point, 
is equal to $|E|+|Leak|$.    
\end{lemma}


\begin{example} [$2$-compartment model, 
Example~\ref{example:continuing} continued]\label{ex:coeff}
 For the model 
 shown 
 in Figure~\ref{figure:firstexample}, 
 the input-output equation was shown earlier in~\eqref{eq:i-o-running-ex}.  Thus, the coefficient map $c: \mathbb{R}^3 \to \mathbb{R}^3$ is given by $c(a_{01},a_{12},a_{21}) = (a_{01}+a_{21}+a_{12},~a_{01}a_{12},~a_{21})$.  The resulting Jacobian matrix can be seen to be generically of rank $3$:
      \begin{align}
          \label{eq:jacobian-running-exa}
{\rm Jac}(c)~=~ \begin{pmatrix}
    1& 1& 1\\
    a_{12} & a_{01} & 0\\
    0 & 0 & 1
\end{pmatrix}~.
      \end{align}
Thus, by Lemma~\ref{lemma:rkjac}, the model is generically locally identifiable.
\end{example}

Lemma~\ref{lemma:rkjac} motivates the following definition.

\begin{definition}[Discrepancy] \label{def:discrepancy}
    Let $\model =(G, In, Out, Leak)$ be a linear compartmental model with at least one input, where $G=(V,E)$.
    Let $c$ be the coefficient map.  
    The \textit{discrepancy} 
    of $\model$ is the number of parameters, $|E|+|Leak|$, minus the rank of the Jacobian matrix, 
${\rm Jac}(c)$ (evaluated at a generic point):
    \begin{align}
        \label{eq:discrepancy-def}
    \mathrm{discrep}(\mathcal{L})~:=~ |E|+|Leak|- {\rm rk}({\rm Jac}(c))~.
    \end{align}
\end{definition}

\begin{remark}[Discrepancy] \label{rem:discrep}
    By construction, 
    discrepancy is always a nonnegative integer. Additionally, by the Dimension Theorem, we can interpret the discrepancy as the dimension of the nullspace of ${\rm Jac}(c)$.
    Finally, as long as the number of coefficients is greater than or equal to $|E|+|Leak|$,
    the fact that ${\rm rk}({\rm Jac}(c))$ 
    equals the dimension of the image of $c$ (see~\cite[Proposition 14.4]{harris1992algebraic}), allows us to conclude that the discrepancy is the 
     difference between the expected dimension 
     ($|E|+|Leak|$) and the true dimension of the image of $c$. 
\end{remark}

\begin{example}[$2$-compartment model, 
Example~\ref{ex:coeff} continued] \label{ex:discrepancy-0}
Recall that the model 
 in Figure~\ref{figure:firstexample} has $2$ edges and $1$ leak, and that the  Jacobian matrix~\eqref{eq:jacobian-running-exa} has rank~$3$.  Thus, this model has discrepancy $0$.
\end{example}

\begin{example}[Model~\#14, Example~\ref{ex:model-14} continued] \label{example:model-14-continued} 
We return to Model~\#14 (shown on the left-hand side of Figure~\ref{figure:model14}).
The coefficient map 
$c: \mathbb{R}^6 \to \mathbb{R}^5$
is given by $c=(c_1,c_2,c_3,d_{1,0},d_{1,1})$, where the coefficients $c_i$ and $d_{1,j}$ are as shown earlier in Example~\ref{ex:model-14}.
It is straightforward to check 
(see the supplementary {\tt Macauley2} file)
that the resulting Jacobian matrix, ${\rm Jac}(c)$, generically has rank $4$.  Thus, as this model has 6 parameters, we conclude that
the discrepancy is 2 and hence (by Lemma~\ref{lemma:rkjac}) the model is unidentifiable.
\end{example}

We restate Lemma~\ref{lemma:rkjac} in terms of discrepancy, as follows:
\begin{lemma}[Discrepancy zero] \label{lem:discrep-0}
    A strongly connected, linear compartmental model
    with at least one input 
    is generically locally identifiable if and only if its discrepancy is zero.
\end{lemma}

\subsection{Identifiability of parameters} \label{sec:identif-param} 
The prior subsection introduced what it means for a model to be identifiable, and in this subsection we 
extend the concept of identifiability to apply to individual parameters.

\begin{definition}[Identifiable function and parameter] \label{def:identifiable-function}
    Let $c:  \mathbb{R}^{|E| + |Leak|}  \rightarrow \mathbb{R}^{k}$ be the coefficient map of a strongly connected, linear compartmental model $\model = (G,In,Out,Leak)$ with at least one input. 
    \begin{enumerate}
        \item 
    A function $f:  \mathbb{R}^{|E| + |Leak|}  \rightarrow \mathbb{R}$ is 
    {\em generically locally identifiable from $c$}
    if for almost every pair $(p,p')\in (\mathbb{R}^{|E| + |Leak|})^2$,
    if $c(p)=c(p')$, then $f(p)=f(p')$. 
    \item 
    A parameter $a_{ij}$ of $\model$ is 
    {\em generically locally identifiable} 
    if the projection function $\pi_{ij}:\mathbb{R}^{|E| + |Leak|}  \rightarrow \mathbb{R}$ where 
    $\pi_{ij}(a) = a_{ij}$ 
    is generically locally identifiable from $c$.
    A parameter that is not locally identifiable is {\em unidentifiable}.
    \end{enumerate}
\end{definition}

\begin{figure}
\centering
 \begin{tikzpicture}[scale=0.65,
    >=Stealth,
    vertex/.style={
        circle,
        draw,
        thick,
        minimum size=0.8cm,
        inner sep=0pt,
        font=\Large
    },
    edge/.style={
        ->,
        thick
    },
    leak/.style={
        ->,
        thick
    }
]

\begin{scope}[xshift=-5.1cm]

\node[vertex] (L1) at (0,3.6) {1};
\node[vertex] (L2) at (-3,0) {2};
\node[vertex] (L3) at (3,0) {3};

\coordinate (Lspecial) at (1.35,5.0);
\draw[thick] (L1.north east) -- (Lspecial);
\draw[thick,fill=white]
    (Lspecial) circle[radius=0.12];

\node (Lin) at (-1.55,5.05) {in};
\draw[edge] (Lin) -- (L1.north west);

\draw[edge]
    ([xshift=-5pt]L1.south west)
    --
    node[left,xshift=-4pt] {$a_{21}$}
    ([xshift=5pt]L2.north east);

\draw[edge]
    ([xshift=12pt]L2.north east)
    --
    node[right,xshift=4pt] {$a_{12}$}
    ([xshift=2pt]L1.south west);

\draw[edge]
    (L2.east)
    --
    node[below] {$a_{32}$}
    (L3.west);

\draw[edge]
    (L3.north west)
    --
    node[right=5pt] {$a_{13}$}
    (L1.south east);

\draw[leak]
    (L1.east)
    --
    node[below] {$a_{01}$}
    ++(1.25,0);

\draw[leak]
    (L2.south)
    --
    node[left=4pt] {$a_{02}$}
    ++(0,-1.25);

\draw[leak]
    (L3.south)
    --
    node[right=4pt] {$a_{03}$}
    ++(0,-1.25);

\draw[thick]
    (-4.25,-2.0) rectangle (4.25,5.85);

\end{scope}

\begin{scope}[xshift=5.1cm]

\node[vertex] (L1) at (0,3.6) {1};
\node[vertex] (L2) at (-3,0) {2};
\node[vertex] (L3) at (3,0) {3};

\coordinate (Lspecial) at (1.35,5.0);
\draw[thick] (L1.north east) -- (Lspecial);
\draw[thick,fill=white]
    (Lspecial) circle[radius=0.12];

\coordinate (Lspecial) at (-5,0.0);
\draw[thick] (L2) -- (Lspecial);
\draw[thick,fill=white]
    (Lspecial) circle[radius=0.12];  

\node (Lin) at (-1.55,5.05) {in};
\draw[edge] (Lin) -- (L1.north west);

\draw[edge, very thick, color=Emerald]
    ([xshift=-5pt]L1.south west)
    --
    node[left,xshift=-4pt] {$a_{21}$}
    ([xshift=5pt]L2.north east);

\draw[edge, very thick, color=Emerald]
    ([xshift=12pt]L2.north east)
    --
    node[right,xshift=4pt] {$a_{12}$}
    ([xshift=2pt]L1.south west);

\draw[edge]
    (L2.east)
    --
    node[below] {$a_{32}$}
    (L3.west);

\draw[edge]
    (L3.north west)
    --
    node[right=5pt] {$a_{13}$}
    (L1.south east);

\draw[leak, very thick, color=Emerald]
    (L1.east)
    --
    node[below] {$a_{01}$}
    ++(1.25,0);

\draw[leak]
    (L2.south)
    --
    node[left=4pt] {$a_{02}$}
    ++(0,-1.25);

\draw[leak]
    (L3.south)
    --
    node[right=4pt] {$a_{03}$}
    ++(0,-1.25);

\draw[thick]
    (-5.35,-2.0) rectangle (4.35,5.85);

\end{scope}

\end{tikzpicture}
   \caption{Model~\#12 (on the left)
   and Model~\#12 with an additional output in compartment $2$ (right).}
   \label{figure:model12}
\end{figure}
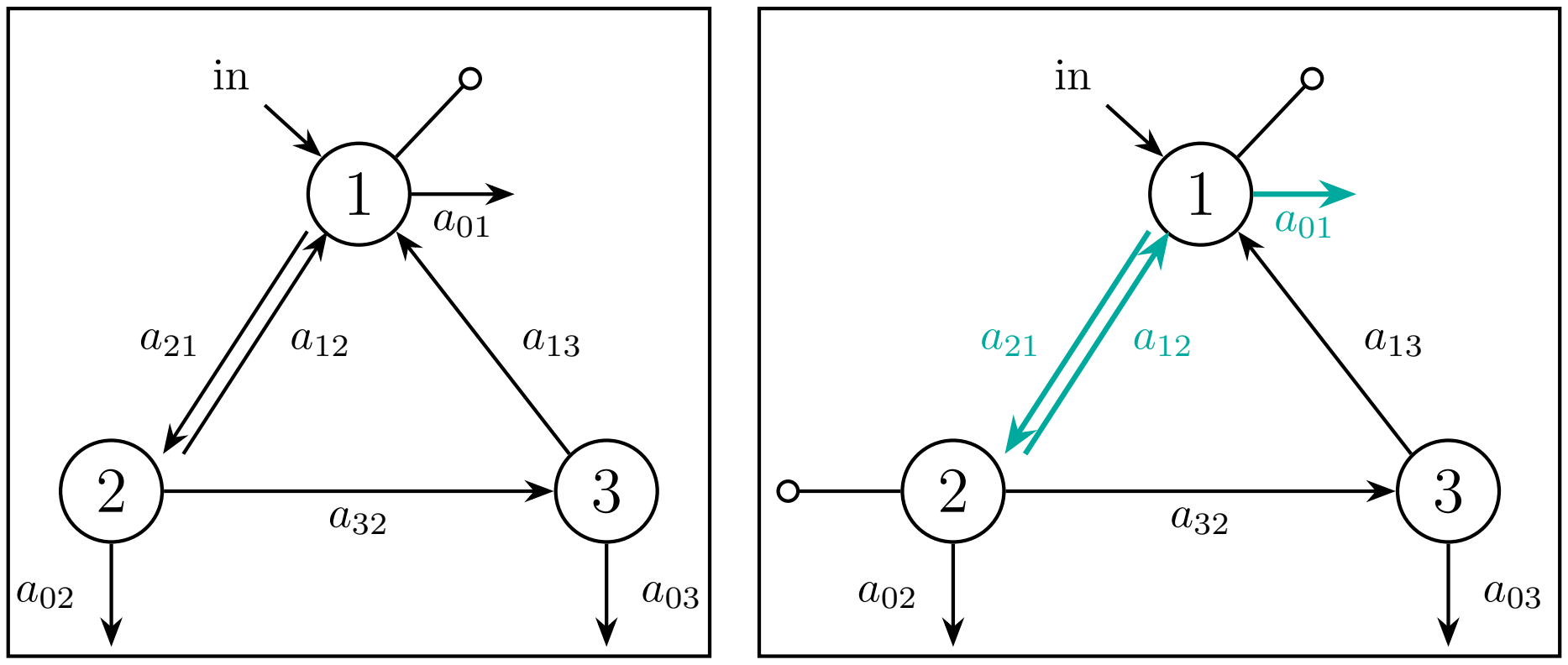

\noindent
 In figures (for instance, in Figure~\ref{figure:model12}), we use thick arrows (shown in color) to indicate parameters that are generically globally identifiable.

The following result,
which is~\cite[Proposition~4.5]{meshkat2018algebraic}, uses the notation $\mathcal{P}_{\model}$ defined earlier in~\eqref{eq:index-set-param}.
\begin{lemma}[Identifiable function] \label{lem:identifiable-function}
     Let $c:  \mathbb{R}^{|E| + |Leak|}  \rightarrow \mathbb{R}^{k}$ be the coefficient map of a strongly connected, linear compartmental model $\model$ with at least one input. A function $f:  \mathbb{R}^{|E| + |Leak|}  \rightarrow \mathbb{R}$ is generically locally identifiable from $c$ if and only if the gradient $\nabla f $ is in the $\mathbb{R}(a_{ij} \mid (j,i) \in \mathcal{P}_{\model})$-span of the rows of the Jacobian matrix ${\rm Jac}(c)$. 
In particular, a parameter $a_{ij}$ of $\model$ is generically locally identifiable if and only if the unit vector 
in $\mathbb{R}^{|E|+|Leak|}$
corresponding to $a_{ij}$, denoted $e_{ij}$, is in the row span of ${\rm Jac}(c)$.
%
\end{lemma}

\begin{example}[Model~\#12 plus output] \label{ex:model-12+out-at-2}
 Consider the model $\model = (G,In,Out,Leak)$ shown on the right-hand side of Figure~\ref{figure:model12}, which is obtained from Model~\#12 (on the left-hand side of Figure~\ref{figure:model12})  
by adding an output at compartment $2$.  
(The name ``Model~\#12'', like Model~\#14, matches the notation of Norton~\cite{norton1982investigation}.)
We have
 $In = \{1\}$, $Out = \{1,2\}$, and $Leak = \{1,2,3\}$; 
 and the model has $7$ parameters.
 %
The $7 \times 7$ Jacobian matrix of the coefficient map, ${\rm Jac}(c)$, is as follows (see the supplementary {\tt Macaulay2} file), where the ordering of the columns is as shown: 
\begin{align}
\label{eq:model-12-with-out-jacobian}
\begin{bNiceMatrix}[first-row]
a_{01} & a_{02} & a_{03} & a_{12} & a_{21} & a_{32} & a_{13} \\ 
\substack{
a_{02}a_{03}+a_{03}a_{12}\\
{}+a_{03}a_{32}+a_{02}a_{13}\\
{}+a_{12}a_{13}+a_{32}a_{13}
}
&
\substack{
a_{01}a_{03}+a_{03}a_{21}\\
{}+a_{01}a_{13}+a_{21}a_{13}
}
&
\substack{
a_{01}a_{02}+a_{01}a_{12}\\
{}+a_{02}a_{21}+a_{01}a_{32}\\
{}+a_{21}a_{32}
}
&
\substack{
a_{01}a_{03}\\
{}+a_{01}a_{13}
}
&
\substack{
a_{02}a_{03}+a_{03}a_{32}\\
{}+a_{02}a_{13}
}
&
\substack{
a_{01}a_{03}+a_{03}a_{21}\\
{}+a_{01}a_{13}
}
&
\substack{
a_{01}a_{02}+a_{01}a_{12}\\
{}+a_{02}a_{21}+a_{01}a_{32}
}
\\[6pt]
\substack{
a_{02}+a_{03}+a_{12}\\
{}+a_{32}+a_{13}
}
&
\substack{
a_{01}+a_{03}\\
{}+a_{21}+a_{13}
}
&
\substack{
a_{01}+a_{02}+a_{12}\\
{}+a_{21}+a_{32}
}
&
a_{01}+a_{03}+a_{13}
&
\substack{
a_{02}+a_{03}\\
{}+a_{32}+a_{13}
}
&
\substack{
a_{01}+a_{03}\\
{}+a_{21}+a_{13}
}
&
\substack{
a_{01}+a_{02}+a_{12}\\
{}+a_{21}+a_{32}
}
\\[6pt]
1 & 1 & 1 & 1 & 1 & 1 & 1
\\[6pt]
0
& a_{03}+a_{13}
& a_{02}+a_{12}+a_{32}
& a_{03}+a_{13}
& 0
& a_{03}+a_{13}
& a_{02}+a_{12}+a_{32}
\\[6pt]
0 & 1 & 1 & 1 & 0 & 1 & 1
\\[6pt]
0 & 0 & a_{21} & 0 & a_{03}+a_{13} & 0 & a_{21}
\\[6pt]
0 & 0 & 0 & 0 & 1 & 0 & 0
\end{bNiceMatrix} ~.
\end{align}

\noindent
This matrix has rank $6$ and hence $\model$ has discrepancy $1$.
Now consider three of the parameters, namely, $a_{01},a_{12},a_{21}$. 
It is straightforward to check (or see the supplementary file) that 
the corresponding three unit vectors lie in the rowspan of ${\rm Jac}(c)$. Therefore, by Lemma~\ref{lem:identifiable-function}, the parameters $a_{01},a_{12},a_{21}$ are generically locally identifiable.  We will consider the remaining four parameters later, in Example~\ref{ex:model-12+out-at-2=continued}.

\end{example}
%

Lemma~\ref{lem:identifiable-function}, when combined with Lemma~\ref{lemma:rkjac}, readily yields the following result.

\begin{lemma}[Model identifiability via parameter identifiability]
    \label{lem:model-iden-via-param}
    A strongly connected, linear compartmental model $\mathcal{L}$ with at least one input is generically locally identifiable if and only if every parameter of $\mathcal{L}$ is generically locally identifiable.
\end{lemma}

The next result investigates what happens to discrepancy when we add inputs and outputs to a model.

\begin{proposition}[Add inputs/outputs]
    \label{prop:discrepancy}
    Let $\mathcal{L}=(G,In,Out,Leak)$ be a strongly connected, linear compartmental model with at least one input.  Let
    $a_{ij}$ be a parameter of $\mathcal{L}$.  
    Assume that $\mathcal{L'}:=(G,In',Out',Leak)$ is obtained from $\mathcal{L}$ by adding inputs and/or outputs (i.e., $In \subseteq In'$ and $Out \subseteq Out'$). The following hold:
    \begin{enumerate}
        \item $\mathrm{discrep}(\mathcal{L'}) \leq \mathrm{discrep}(\mathcal{L})$.
        \item If $a_{ij}$ is a generically locally identifiable parameter of $\model$, then $a_{ij}$ is also a generically locally identifiable parameter of $\model'$.
        \item If there exists a parameter $a_{ij}$ that is 
        an unidentifiable parameter of $\model$, 
        but is 
        a generically locally identifiable parameter of $\model'$, 
        then $\mathrm{discrep}(\mathcal{L'}) <  \mathrm{discrep}(\mathcal{L})$.
    \end{enumerate}
\end{proposition}

\begin{proof}
Let $c:\mathbb{R}^{|E| + |Leak|}  \rightarrow \mathbb{R}^{k}$ (respectively, $c':\mathbb{R}^{|E| + |Leak|}  \rightarrow \mathbb{R}^{k'}$) denote the coefficient map of $\model$ (respectively, $\model'$).   The only difference between $\model$ and $\model'$ is the presence of additional inputs and/or outputs, so we can view $c'$ as an extension of $c$, specifically, projecting $c'$ on the first $k$ coordinates recovers $c$ (due to the form of the input-output equations~\eqref{eq:io-det}).  Thus, ${\rm Jac}(c)$ is the submatrix of ${\rm Jac}(c')$ obtained by taking the first $k$ rows of ${\rm Jac}(c')$.  Using this fact, plus the formula for discrepancy~\eqref{eq:discrepancy-def}, we obtain part~$(1)$.

Part (2) follows from Lemma~\ref{lem:identifiable-function} and the fact that the row span of ${\rm Jac}(c)$ is a subspace of the row span of ${\rm Jac}(c')$, which implies that if $e_{ij}$ is in the row span of ${\rm Jac}(c)$ than it is also in the row span of ${\rm Jac}(c')$.  

For part (3), assume that $a_{i'j'}$ is a  generically locally identifiable parameter of $\model'$, but is an unidentifiable parameter of $\model$. 
Thus, by Lemma~\ref{lem:identifiable-function}, the unit vector $e_{i'j'}$ is in the row span of ${\rm Jac}(c')$, but not that of ${\rm Jac}(c)$.  We conclude, using part~(1) and equation~\eqref{eq:discrepancy-def},
that $\mathrm{discrep}(\mathcal{L'}) <  \mathrm{discrep}(\mathcal{L})$.
\end{proof}


One goal of this work is to present algorithms that transform an unidentifiable model into one that is identifiable, by incrementally decreasing discrepancy. 
We will use Proposition~\ref{prop:discrepancy} to guarantee such a drop in discrepancy. 
Also, one of our algorithms relies on computing matroids, so in the next section we provide background on the relationship between identifiability and matroids. 

We end this section by presenting, in Table~\ref{tab:models}, a summary of the running examples in this work.

\begin{table} [ht] 
    \centering
\begin{tabular} {l | c | c | c}
Model & Discrepancy  
& Unidentifiable parameters & Figure/Example \\
\hline
\hline
     2-compartment model & 0  & $\varnothing$ & Fig.~\ref{figure:firstexample}, Ex.~\ref{example:continuing}  \\
     Model \#12 & 2  & $\{a_{01},a_{02},a_{03},a_{12},a_{21},a_{32},a_{13}\}$ & Fig.~\ref{figure:model12}, Ex.~\ref{ex:model-12-kernel} \\
     Model \#12 + out at 2 & 1 & $\{a_{02},a_{03},a_{32},a_{13}\}$& Fig.~\ref{figure:model12}, Ex.~\ref{ex:model-12+out-at-2}\\
     Model \#14 & 2& $\{a_{01},a_{02},a_{13},a_{21},a_{23},a_{32}\}$& Fig.~\ref{figure:model14}, Ex.~\ref{ex:model-14} \\
      Model \#14 + out at 2 & 0& $\varnothing$ & Fig.~\ref{figure:model14}, Ex.~\ref{ex:model-14-apply-prop} \\
     5-compartment model & 2  & $\{a_{01},a_{21},a_{32},a_{42},a_{52},a_{43},a_{34},a_{54},a_{15},a_{35}\}$ & Fig.~\ref{figure:5comp}, Ex.~\ref{example:5compwout} \\
     5-compartment model + out at 2  & 1 & $\{a_{32},a_{42},a_{43},a_{34},a_{54}\}$ & Fig.~\ref{figure:5comp}, Ex.~\ref{example:5comp}
\end{tabular}
    \caption{Linear compartmental models that appear throughout this work. The last column lists, for each model, the figure that depicts this model and the example in which the model first appears.}
    \label{tab:models}
\end{table}

\section{Identifiability and matroids}
\label{section:matroids}

Let $\mathcal{L}=(G,In,Out,Leak)$ be a strongly connected, linear compartmental model with coefficient map $c$. 
Recall from the previous section
that a parameter $a_{ij}$ is locally  identifiable if and only if the unit vector $e_{ij}$ is in the row span of the Jacobian matrix of $c$ (Lemma~\ref{lem:identifiable-function}). This condition can be restated in terms of an associated matroid and its dual.  The aim of this section is to make this translation, following the presentation in the work of Meshkat, Rosen, and Sullivant~\cite{meshkat2018algebraic}.

We begin with basic definitions from matroid theory.


\begin{definition}[Matroid] \label{def:matroid}
Let $\mathcal{I}$ be a collection of subsets of a finite set $E$
satisfying the following conditions:

\begin{enumerate}
    \item $\varnothing \in \mathcal{I}$,
    \item If $X \in \mathcal{I}$ and $Y \subseteq X$, then $Y \in \mathcal{I}$,
    \item If $X,Y \in \mathcal{I}$ with $|X| < |Y|$, then there exists
    $y \in Y$ such that $X \cup \{y\} \in \mathcal{I}$.
\end{enumerate}
The pair $\mathcal M = (E,\mathcal{I})$ is called a \emph{matroid}, the set $E$ is the {\em ground set}, and the elements of
$\mathcal{I}$ are \emph{independent sets}.  Subsets of $E$ that are not in $\mathcal I$ are \emph{dependent sets}.  A maximally independent set is called a \emph{basis} of $\mathcal M$. A minimally dependent set is a \emph{circuit} of $\mathcal M$.  All bases of a matroid have the same size~\cite{oxley2006matroid}; this number is called the \emph{rank} of $\mathcal M$. An element in a circuit by itself is a \emph{loop}. 
If some element $y \in E$ belongs to every basis, then $y$ is a \emph{co-loop}.  
\end{definition}

\begin{remark}
Any matroid can be completely described by its independent sets, its bases, or its circuits.     
\end{remark}

\subsection{Matroids associated to linear compartmental models}
We associate a matroid to each linear compartmental model, as follows.
\begin{definition}[Matroid associated to $\mathcal L$] \label{def:matroid-of-model}
    Let $\mathcal L$ be a linear compartmental model with at least one input.  Let $c$ denote the coefficient map, and let $N_{c}$ denote any matrix whose 
    rows form a spanning set for the nullspace of ${\rm Jac}(c)$. The \emph{matroid associated to $\mathcal L$} is the matroid $\mathcal M_{\mathcal L}=(E_{\mathcal L}, \mathcal I_{\mathcal L})$ where the ground set is the set of all parameters, 
    $E_{\mathcal L} = \{ a_{ij} \ | \ (j,i) \in \mathcal P_{\mathcal L} \}$, and a subset 
    $I \subseteq E_{\mathcal L}$
    is in 
    $\mathcal{I}_{\mathcal L}$ if and only if the columns of $N_{c}$ indexed by $I$ are linearly independent over $\mathbb{R}(a_{ij} \mid (j,i) \in \mathcal{P}_{\model})$.
 \end{definition}

In Definition~\ref{def:matroid-of-model}, the matroid $\mathcal{M}_{\mathcal L}$ is independent of the choice of 
     the matrix $N_c$ (equivalently, the
     spanning set of the nullspace of ${\rm Jac}(c)$); this fact follows easily from elementary linear algebra.

 \begin{remark}[$\mathcal M_{\mathcal L}$ is a linear matroid] \label{rem:linear-matroid}
     A matroid that is defined in terms of the linear independence of columns of a matrix is a \emph{linear matroid}.   Also, in the context of Definition~\ref{def:matroid-of-model}, if we evaluate the matrix $N_c$ at a generic point
     $(a_{ij}^*)_{(j,i) \in \mathcal{P}_{\mathcal{L}}}$ in $\mathbb{R}^{|E|+ |Leak|}$, 
     the resulting linear matroid also equals $\mathcal M_{\mathcal L}$.
 \end{remark}

\begin{example}[Model~\#12] \label{ex:model-12-kernel}
Let $\model$ denote Model~\#12, shown on the left-hand side of Figure~\ref{figure:model12}.  The 
Jacobian matrix of the coefficient map\footnote{This coefficient map is shown later, in the {\tt Macaulay2} code at the end of this example.} 
is a $5 \times 7$
matrix that 
consists of the first five rows of the Jacobian matrix displayed earlier in Example~\ref{ex:model-12+out-at-2} (see supplementary file): 

\begin{align*}
\begin{bNiceMatrix}[first-row]
a_{01} & a_{02} & a_{03} & a_{12} & a_{21} & a_{32} & a_{13} \\ 
\substack{
a_{02}a_{03}+a_{03}a_{12}\\
{}+a_{03}a_{32}+a_{02}a_{13}\\
{}+a_{12}a_{13}+a_{32}a_{13}
}
&
\substack{
a_{01}a_{03}+a_{03}a_{21}\\
{}+a_{01}a_{13}+a_{21}a_{13}
}
&
\substack{
a_{01}a_{02}+a_{01}a_{12}\\
{}+a_{02}a_{21}+a_{01}a_{32}\\
{}+a_{21}a_{32}
}
&
\substack{
a_{01}a_{03}\\
{}+a_{01}a_{13}
}
&
\substack{
a_{02}a_{03}+a_{03}a_{32}\\
{}+a_{02}a_{13}
}
&
\substack{
a_{01}a_{03}+a_{03}a_{21}\\
{}+a_{01}a_{13}
}
&
\substack{
a_{01}a_{02}+a_{01}a_{12}\\
{}+a_{02}a_{21}+a_{01}a_{32}
}
\\[6pt]
\substack{
a_{02}+a_{03}+a_{12}\\
{}+a_{32}+a_{13}
}
&
\substack{
a_{01}+a_{03}\\
{}+a_{21}+a_{13}
}
&
\substack{
a_{01}+a_{02}+a_{12}\\
{}+a_{21}+a_{32}
}
&
a_{01}+a_{03}+a_{13}
&
\substack{
a_{02}+a_{03}\\
{}+a_{32}+a_{13}
}
&
\substack{
a_{01}+a_{03}\\
{}+a_{21}+a_{13}
}
&
\substack{
a_{01}+a_{02}+a_{12}\\
{}+a_{21}+a_{32}
}
\\[6pt]
1 & 1 & 1 & 1 & 1 & 1 & 1
\\[6pt]
0
& a_{03}+a_{13}
& a_{02}+a_{12}+a_{32}
& a_{03}+a_{13}
& 0
& a_{03}+a_{13}
& a_{02}+a_{12}+a_{32}
\\[6pt]
0 & 1 & 1 & 1 & 0 & 1 & 1
\end{bNiceMatrix} ~.
\end{align*}

\noindent 
The rows of the following matrix span the nullspace of $\Jac(c)$:
     \begin{align}
    \label{eq:model-12-nullspace}         
N_c ~=~
\begin{bNiceMatrix}[first-row]
    a_{01} & a_{02} & a_{03} & a_{12} & a_{21} & a_{32} & a_{13} \\ 
0 & -a_{32} & a_{13} & 0 & 0 & a_{32} & -a_{13} \\
a_{21} & -a_{12} & -a_{13} & a_{12} & -a_{21} & 0 & a_{13}
\end{bNiceMatrix}  ~.  
     \end{align}

\noindent 
It is easy to see that the columns of $N_c$ indexed by $a_{03}$ and $a_{13}$ are scalar multiples of each other.  Similarly, the columns indexed by $a_{01}$, $a_{12}$, and $a_{21}$ are scalar multiples of each other.  Thus, the set $\{ a_{03},a_{13} \}$ is a  dependent set of the matroid 
$\mathcal M_{\mathcal L}$, as are the following three sets:
$\{ a_{01},a_{12} \}$, 
$\{ a_{01},a_{21} \}$, and 
$\{ a_{12},a_{21} \}$. 
The remaining $17$ size-$2$ subsets of the parameters are readily seen to be independent and thus are the bases of $\mathcal M_{\mathcal L}$, as follows:
\begin{align}
    \label{eq:bases-of-Model-12}
    \notag
 &\{a_{01},a_{02}\}~,
 \{a_{01},a_{03}\}~,
 \{a_{01},a_{13}\}~,
 \{a_{01},a_{32}\}~,
 \{a_{02},a_{03}\}~,
 \{a_{02},a_{12}\}~,
 \{a_{02},a_{13}\}~,
 \{a_{02},a_{21}\}~,
 \{a_{02},a_{32}\}~,
\\
 &\{a_{03},a_{12}\}~,
 \{a_{03},a_{21}\}~,
 \{a_{03},a_{32}\}~,
 \{a_{12},a_{13}\}~,
 \{a_{12},a_{32}\}~, 
 \{a_{13},a_{21}\}~,
 \{a_{13},a_{32}\}~, 
 \{a_{21},a_{32}\}~.
\end{align}

%
Alternatively, we can use the {\tt Matroids.m2} package~\cite{MatroidsArticle} in {\tt Macaulay2}~\cite{M2} to find the bases, as follows (our code makes use of dual matroids, which will be explained later in this section):  
\begin{verbatim}
i1 : loadPackage("Matroids.m2");
i2 : params = {a01, a02, a03, a12, a21, a32, a13};
i3 : R = QQ[params]
i4 : c ={a01*a02*a03+a01*a03*a12+a01*a02*a13+a01*a12*a13+a02*a03*a21+a02*a13*a21+
         a01*a03*a32+a01*a13*a32+a03*a21*a32,
         a01*a02+a01*a03+a02*a03+a01*a12+a03*a12+a01*a13+a02*a13+a12*a13+a02*a21+
         a03*a21+a13*a21+a01*a32+a03*a32+a13*a32+a21*a32,
         a01+a02+a03+a12+a13+a21+a32,
         a02*a03+a03*a12+a02*a13+a12*a13+a03*a32+a13*a32,
         a02+a03+a12+a13+a32};
i5 : Jac = transpose (jacobian (matrix {c}));
i6 : dualModelMatroid = matroid Jac;
i7 : modelMatroid = dual dualModelMatroid;
i9 : B = bases modelMatroid;
i10 :B = apply(B, j->apply(toList j, i -> params#i))

o10 = {{a32, a13}, {a21, a13}, {a13, a12}, {a02, a13}, {a01, a13}, {a21, a32}, 
        ----------------------------------------------------------------------
       {a32, a12}, {a32, a03}, {a32, a02}, {a01, a32}, {a21, a03}, {a21, a02}, 
       ----------------------------------------------------------------------
       {a03, a12}, {a02, a12}, {a02, a03}, {a01, a03}, {a01, a02}}
\end{verbatim}
%
%
The $17$ bases in the above output match the ones listed earlier, in~\eqref{eq:bases-of-Model-12}, just in a different order.
\end{example}

The following result follows readily from Remark~\ref{rem:discrep} and the relevant  
definitions.

\begin{lemma} \label{lem:formula-discrep}
If $\mathcal{L}=(G,In,Out,Leak)$ is a strongly connected, linear compartmental model with at least one input, then the following equality holds:
$$ \discrep(\mathcal L) ~=~ {\rm rank}(\mathcal M_{\mathcal L})~.$$
\end{lemma}

\begin{example}[Model \#12, 
Example~\ref{ex:model-12-kernel}  continued]\label{ex:model-12-rank}
We revisit Model~\#12, which we denote by $\model$.
Recall from Example~\ref{ex:model-12-kernel} that the bases of the matroid $\mathcal M_{\mathcal L}$ have size~$2$.  Thus, $\mathcal M_{\mathcal L}$ has rank $2$ and so (by Lemma~\ref{lem:formula-discrep}) $\model$ has discrepancy $2$.
\end{example}

Lemma~\ref{lem:formula-discrep} 
easily allows us to extend Lemmas~\ref{lem:discrep-0}
and~\ref{lem:model-iden-via-param}, as follows:
\begin{proposition}[Identifiable model] \label{prop:discrep-0}
If $\mathcal{L}=(G,In,Out,Leak)$ is a strongly connected, linear compartmental model with at least one input, then  the following are equivalent:
    \begin{enumerate}
        \item $\model$ is generically locally identifiable;
        \item every parameter of $\model$ is generically locally identifiable;
        \item $\discrep(\mathcal L) =0$;
        \item ${\rm rank}(\mathcal M_{\mathcal L})=0$.
    \end{enumerate}
\end{proposition}

Sometimes we will reason about $\mathcal M_{\mathcal L}$ by reasoning about its dual matroid $\mathcal M^*_{\mathcal L}$.  Given a matroid $\mathcal M = (E, \mathcal I)$, its dual $\mathcal M^*$ is the matroid on the same ground set $E$ such that the bases of $\mathcal M^{*}$ are obtained by taking the complements of the bases of $\mathcal M$. Thus, the rank of $\mathcal M^*$ equals $|E| - \textrm{rank}(\mathcal M)$. Moreover, dualizing is an involution; i.e., $\mathcal M = (\mathcal{M}^{*})^*$.  

In the setting of linear compartmental models, we have the following:
    \begin{lemma}[Dual matroid] \label{lem:matroid-model-columns}
        Let  $\mathcal L$ be a linear compartmental model with coefficient map $c$ and associated matroid $\mathcal M_{\mathcal L}$.  The dual matroid $\mathcal M^*_{\mathcal{L}}$ is the matroid on 
        $E_{\mathcal L} = \{ a_{ij} \ | \ (j,i) \in \mathcal P_{\mathcal L} \}$ in which $I \subseteq E_{\mathcal L}$ is independent if and only if the columns of ${\rm Jac}(c)$ indexed by $I$ are linearly independent over  $\mathbb{R}(a_{ij} \mid (j,i) \in \mathcal{P}_{\model})$.
    \end{lemma}

\begin{example}[Model \#12, 
Example~\ref{ex:model-12-rank}  continued]\label{example:model-12-dual} We return to Model~\#12.  The bases of the dual matroid $\mathcal M^*_{\mathcal L}$ are the complements of the bases of $M_{\mathcal L}$ shown earlier in Example~\ref{example:model-12-dual}: 
$\{a_{01},a_{02},a_{03},a_{12},a_{21}\}$,
$\{a_{01},a_{02},a_{03},a_{12},a_{32}\}$,
$\{a_{01},a_{02},a_{03},a_{21},a_{32}\}$,
$\{a_{01},a_{03},a_{12},a_{21},a_{32}\}$,
$\{a_{02},a_{03},a_{12},a_{21},a_{32}\}$,
$\{a_{01},a_{02},a_{03},a_{12},a_{13}\}$,
$\{a_{01},a_{02},a_{03},a_{21},a_{13}\}$,
$\{a_{01},a_{02},a_{12},a_{21},a_{13}\}$,
$\{a_{01},a_{03},a_{12},a_{21},a_{13}\}$,
$\{a_{02},a_{03},a_{12},a_{21},a_{13}\}$,
$\{a_{01},a_{02},a_{12},a_{32},a_{13}\}$,
$\{a_{01},a_{03},a_{12},a_{32},a_{13}\}$,
$\{a_{01},a_{02},a_{21},a_{32},a_{13}\}$,
$\{a_{01},a_{03},a_{21},a_{32},a_{13}\}$,
$\{a_{01},a_{12},a_{21},a_{32},a_{13}\}$,
$\{a_{02},a_{12},a_{21},a_{32},a_{13}\}$,
$\{a_{03},a_{12},a_{21},a_{32},a_{13}\}$.

\end{example}

\noindent In regards to identifiability of parameters, properties of matroids and their duals yield the following equivalences:

\begin{proposition}[Identifiable parameter] \label{prop:matroid-equivalence}
Let $\mathcal{L}=(G,In,Out,Leak)$ be a strongly connected, linear compartmental model with at least one input.
Let $c$ denote the coefficient map, and 
let $N_{c}$ denote any matrix whose 
    rows form a spanning set for the nullspace of ${\rm Jac}(c)$.
For any parameter $a_{ij}$ of $\model$, 
the following are equivalent:
\begin{enumerate}
    \item the parameter $a_{ij}$ is generically locally identifiable;
      \item the unit vector $e_{ij}$ lies in the row span of ${\rm Jac}(c)$;
      \item the column of $N_c$ that corresponds to $a_{ij}$ is the 0 vector;
      \item the set $\{a_{ij}\}$ is a circuit of ${\mathcal M}_{\mathcal L}$;
      \item the parameter $a_{ij}$ is contained in no basis of ${\mathcal M}_{\mathcal L}$;
      \item  the parameter $a_{ij}$ is contained in every basis of ${\mathcal M}^*_{\mathcal L}$;
    \item the parameter $a_{ij}$ is contained in no circuit of ${\mathcal M}^*_{\mathcal L}$.
  
\end{enumerate}
\end{proposition}

\begin{proof}
    The equivalence between items~1 and~2 is Lemma~\ref{lem:identifiable-function}.  The equivalences 
    $2 \Leftrightarrow 3 \Leftrightarrow 4$ and 
    $3 \Leftrightarrow 5 \Leftrightarrow 6 \Leftrightarrow 7$ follow easily from definitions and elementary linear algebra.
\end{proof}

\begin{remark}[Loop and co-loop]
Items~4 and~6 of Proposition~\ref{prop:matroid-equivalence} can be restated in the language of matroids as follows: 
\begin{itemize}
    \item[4.] the parameter $a_{ij}$ is a \emph{loop} of ${\mathcal M}_{\mathcal L}$; 
    \item[6.] the parameter $a_{ij}$ is a \emph{co-loop} of ${\mathcal M}^*_{\mathcal L}$. 
\end{itemize}
\end{remark}

The following procedure follows directly from Proposition~\ref{prop:matroid-equivalence} (specifically, the equivalence between parts~1 and~3). 

\begin{procedure}[Identifiable and unidentifiable parameters] \label{proc:idlist} 
~

\noindent
{\bf Input:} A strongly connected, linear compartmental model $\mathcal{L}=(G,In,Out,Leak)$ with at least one input.

\noindent
{\bf Output:} $Ident(\model)$ and $Unident(\model)$, the set of generically locally identifiable and unidentifiable parameters of $\mathcal{L}$, respectively.

\noindent
{\bf Steps:} 
\begin{enumerate}
    \item Initialize $Ident(\model):= \varnothing$ and $Unident(\model) := \varnothing$.
    \item Compute the coefficient map of $\model$, which we denote by $c$.
    \item Compute a matrix $N_c$ whose rows span the nullspace of ${\rm Jac}(c)$. 
    \item For each zero column of $N_c$, append the corresponding parameter $a_{ij}$ to $Ident(\model)$.
    \item For each \uline{nonzero} column of $N_c$, append the corresponding parameter $a_{ij}$ to $Unident(\model)$.
    %
    %
    \item Return $Ident(\model)$ and $Unident(\model)$.
\end{enumerate}

\end{procedure}

We illustrate Procedure~\ref{proc:idlist} through several examples.

\begin{example} [$2$-compartment model, 
Example~\ref{ex:discrepancy-0} continued]\label{ex:ioeq2}
Recall that for the model $\model$ in Figure~\ref{figure:firstexample},
the Jacobian matrix ${\rm Jac}(c)$, in~\eqref{eq:jacobian-running-exa}, is a full-rank $3 \times 3$ matrix.  
Thus, the nullspace of ${\rm Jac}(c)$ is trivial and is the rowspace of the following matrix:
\[
N_c ~=~
\begin{bNiceMatrix}[first-row]
    a_{01} & a_{12} & a_{21} \\ 
        0 & 0 & 0 
\end{bNiceMatrix}  ~.  
\]
Procedure~\ref{proc:idlist} 
therefore 
returns all parameters of the model as being generically locally identifiable:
$\mathrm{Ident}(\model) =\{a_{01},a_{12},a_{21}\}$ 
and 
$\mathrm{Unident}(\model) =\varnothing$. 
This is consistent with what we saw earlier: this model is generically locally identifiable.
\end{example}

\begin{example}[Model~\#12, 
Example~\ref{example:model-12-dual} continued] 
    \label{ex:model-12-params-iden}
Recall that for the model on the left-hand side of Figure~\ref{figure:model14}, the matrix $N_c$, shown earlier in~\eqref{eq:model-12-nullspace}, has no zero columns. 
Procedure~\ref{proc:idlist} 
therefore 
returns all parameters of the model as being unidentifiable:
$\mathrm{Ident}(\model) = \varnothing$ 
and 
$\mathrm{Unident}(\model) =\{a_{01}, a_{02}, a_{03}, a_{12}, a_{13}, a_{21}, a_{31} \}$. 
\end{example}

\begin{example}[Model~\#12 plus output, Example~\ref{ex:model-12+out-at-2} continued] \label{ex:model-12+out-at-2=continued}
We revisit the model on the right-hand side of Figure~\ref{figure:model12}. 
The Jacobian matrix was shown earlier in Example~\ref{ex:model-12+out-at-2}, and 
the matrix $N_c$ can be chosen as follows (see supplementary file):
\[
N_c ~=~
\begin{bNiceMatrix}[first-row]
a_{01} & a_{02} & a_{03} & a_{12} & a_{21} & a_{32} & a_{13}
 \\ 
0 & -a_{32} & a_{13} & 0 & 0 & a_{32} & -a_{13}
\end{bNiceMatrix}~.
\]
%
%
Following Procedure~\ref{proc:idlist}, we conclude that 
$\mathrm{Ident}(\model)=\{ a_{01},a_{12},a_{21}\}$ 
and $\mathrm{Unident}(\model)=\{ a_{02},a_{03},a_{13},a_{32} \}$.  (Recall that we had previously seen that the parameters $a_{01},a_{12},a_{21}$ are generically locally identifiable, i.e.,
$\mathrm{Ident}(\model) \supseteq \{a_{01},a_{12},a_{21}\}$.)
\end{example}

\begin{example}[Model \#14, 
Example~\ref{example:model-14-continued} continued] 
    \label{ex:model-14-continued-again}
We revisit Model~\#14 (the model on the left-hand side of Figure~\ref{figure:model14}).
We can choose the following matrix $N_c$ (see supplementary file):
\[
N_c ~=~
\begin{bNiceMatrix}[first-row]
a_{01} & a_{02} &  a_{13} & a_{21} & a_{23} & a_{32} \\ 
-a_{13}a_{21}-a_{21}a_{23} & a_{13}a_{32} & -a_{13}a_{23} & a_{13}a_{21}+a_{21}a_{23} & a_{13}a_{23} & -a_{13}a_{32} \\
-a_{02}a_{21} & a_{02}a_{32} & -a_{13}a_{23} & a_{02}a_{21} & a_{13}a_{23}-a_{23}a_{32} & -a_{02}a_{32}+a_{23}a_{32}
\end{bNiceMatrix}  ~.  
\]
Procedure~\ref{proc:idlist} now yields $Ident(\model) = \varnothing$ and $Unident(\model) = \{a_{01}, a_{02}, a_{13}, a_{21}, a_{23}, a_{32} \}$. 
It is straightforward to see that the columns labeled by
$a_{01}$ and $a_{21}$ are scalar multiples of each other, but no other pairs of columns are dependent.  We conclude that the bases of $\mathcal{M}_{\model}$ are all size-$2$ subsets of the parameters, except $\{a_{01},a_{21}\}$.




%
\end{example}

\begin{figure}[!ht]
\centering
\begin{tikzpicture}[scale=0.75,
    >=Stealth,
    vertex/.style={
        circle,
        draw,
        thick,
        minimum size=0.75cm,
        inner sep=0pt,
        font=\Large
    },
    edge/.style={->, thick},
    leak/.style={->, thick}
]

\begin{scope}[xshift=-5.1cm]
\node[vertex] (v1) at (-2.853,1.765) {1};
\node[vertex] (v2) at (-1.763,-1.427) {2};
\node[vertex] (v3) at ( 1.763,-1.427) {3};
\node[vertex] (v4) at ( 2.853, 1.765) {4};
\node[vertex] (v5) at ( 0.000, 3.745) {5};

\node (input) at (-4.05,3.05) {in};
\draw[edge] (input) -- (v1.north west);

\draw[edge]
    (v5.south west)
    -- node[above left=0pt] {$a_{15}$}
    (v1.north east);

\draw[leak]
    (v1.south west)
    -- node[above=5pt] {$a_{01}$}
    ++(-0.85,-0.72);

\draw[edge]
    (v1.south east)
    -- node[left=2pt] {$a_{21}$}
    (v2.north west);

\draw[edge]
    (v2.north)
    -- node[left=3pt] {$a_{52}$}
    (v5.south);

\draw[edge]
    (v5.south east)
    -- node[left=3pt] {$a_{35}$}
    (v3.north);

\draw[edge]
    (v2.east)
    -- node[below=3pt] {$a_{32}$}
    (v3.west);

\draw[edge]
    (v2.north east)
    -- node[above left=0pt] {$a_{42}$}
    (v4.south west);

%

\coordinate (p43start) at (1.9500,-0.9800);
\coordinate (p43end)   at (2.7000, 1.1500);

\draw[edge]
    (p43start)
    -- node[pos=.6, left=0pt] {$a_{43}$}
    (p43end);

\coordinate (p34start) at (2.2276,-1.2423);
\coordinate (p34end)   at (3.1076, 1.3347);

\draw[edge]
    (p34end)
    -- node[below right=2pt] {$a_{34}$}
    (p34start);

\draw[edge]
    (v4.north west)
    -- node[above right=0pt] {$a_{54}$}
    (v5.east);

\coordinate (topend) at (0,5.15);

\draw[thick]
    (v5.north) -- (topend);

\draw[thick,fill=white]
    (topend) circle[radius=0.10];

\draw[thick]
    (-4.75,-2.75) rectangle (4.25,5.55);
\end{scope}

\begin{scope}[xshift=5.1cm]

\node[vertex] (v1) at (-2.853,1.765) {1};
\node[vertex] (v2) at (-1.763,-1.427) {2};
\node[vertex] (v3) at ( 1.763,-1.427) {3};
\node[vertex] (v4) at ( 2.853, 1.765) {4};
\node[vertex] (v5) at ( 0.000, 3.745) {5};

\node (input) at (-4.05,3.05) {in};
\draw[edge] (input) -- (v1.north west);

\draw[edge, very thick, color=Emerald]
    (v5.south west)
    -- node[above left=0pt] {$a_{15}$}
    (v1.north east);

\draw[leak, very thick, color=Emerald]
    (v1.south west)
    -- node[above=5pt] {$a_{01}$}
    ++(-0.85,-0.72);

\draw[edge, very thick, color=Emerald]
    (v1.south east)
    -- node[left=2pt] {$a_{21}$}
    (v2.north west);

\draw[edge, very thick, color=Emerald]
    (v2.north)
    -- node[left=3pt] {$a_{52}$}
    (v5.south);

\draw[edge, very thick, color=Emerald]
    (v5.south east)
    -- node[left=3pt] {$a_{35}$}
    (v3.north);

\draw[edge]
    (v2.east)
    -- node[below=3pt] {$a_{32}$}
    (v3.west);

\draw[edge]
    (v2.north east)
    -- node[above left=0pt] {$a_{42}$}
    (v4.south west);

%

\coordinate (p43start) at (1.9500,-0.9800);
\coordinate (p43end)   at (2.7000, 1.1500);

\draw[edge]
    (p43start)
    -- node[pos=.6, left=0pt] {$a_{43}$}
    (p43end);

\coordinate (p34start) at (2.2276,-1.2423);
\coordinate (p34end)   at (3.1076, 1.3347);

\draw[edge]
    (p34end)
    -- node[below right=2pt] {$a_{34}$}
    (p34start);

\draw[edge]
    (v4.north west)
    -- node[above right=0pt] {$a_{54}$}
    (v5.east);

\coordinate (topend) at (0,5.15);

\draw[thick]
    (v5.north) -- (topend);

\draw[thick,fill=white]
    (topend) circle[radius=0.10];

\coordinate (bottomend) at (-3.15,-1.427); 

\draw[thick]
    (v2.west) -- (bottomend);

\draw[thick,fill=white]
    (bottomend) circle[radius=0.10];

\draw[thick]
    (-4.75,-2.75) rectangle (4.25,5.55);
\end{scope}     

\end{tikzpicture}
\caption{A $5$-compartment model and the same model with an additional output in compartment 2.}
\label{figure:5comp}
\end{figure}
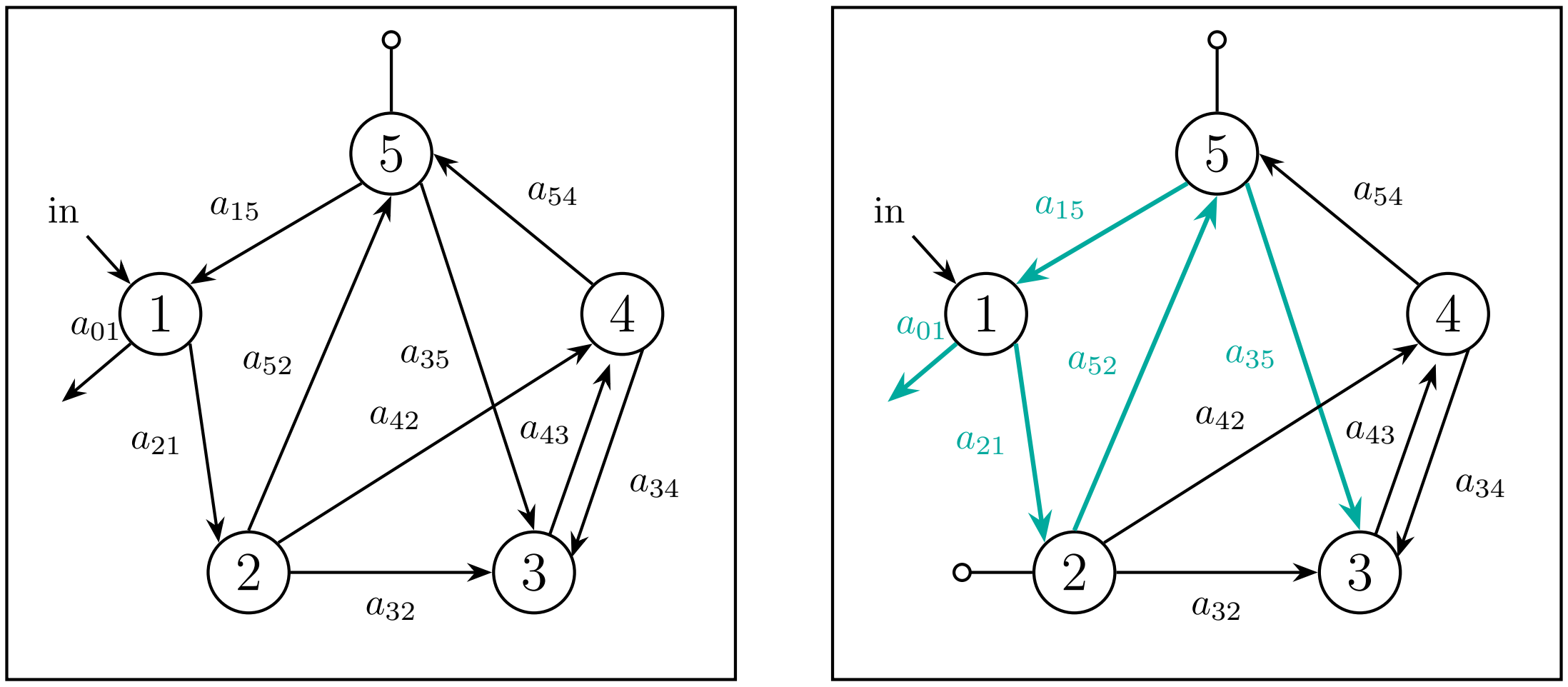

\begin{example}[$5$-compartment model] \label{example:5compwout}
   Consider the model 
    $\model=(G,In,Out,Leak)$
    in  Figure~\ref{figure:5comp}, 
    in which $In=\{1\}$, $Out=\{5\}$, and $Leak=\{1\}$.
   %
    This model has 10 parameters, and the discrepancy is 2.  
    Due to the many parameters, it is somewhat difficult to compute $N_c$ directly.  We therefore compute $N_c$ after evaluating at the following random choice of parameters, as in Remark~\ref{rem:linear-matroid}: $a_{01}=1,a_{21}= 1 , a_{32} = 3, a_{42}= 1, a_{52} = 2, 
     a_{43} =1, a_{34} =1, a_{54} =2, a_{15}= 2 , a_{35}= 1 $. (Here, we computed the matroid at several randomly chosen points and selected one that yielded the same matroid as the others while giving a simpler presentation of $N_c.)$ We obtain the following matrix (see supplementary file): 

    \[
N_c ~=~
\begin{bNiceMatrix}[first-row]
a_{01} & a_{21} & a_{32} & a_{42} & a_{52} & a_{43} & a_{34} & a_{54} & a_{15} & a_{35} \\
0 & 0 & 1 & -1 & 0 & -1 & -1 & 2 & 0 & 0 \\
11 & -11 & 3 & -31 & 22 & 12 & 30 & 0 & -44 & 8
\end{bNiceMatrix}
\] 
    %
     %
     Procedure~\ref{proc:idlist} now yields 
     $\mathrm{Ident}(\mathcal L)=\varnothing$ and $\mathrm{Unident}(\mathcal L)=\{a_{01},a_{21},a_{32},a_{42},a_{52},a_{43},a_{34},a_{54},a_{15},a_{35} \}$.
    
    Next, the columns labeled by 
    $a_{01},a_{21}, a_{52},a_{15},a_{35}$ are scalar multiples of each others; this yields ${5 \choose {2}}=10$ pairs of dependent columns.  The remaining ${10 \choose 2}-10=35$ pairs of columns are linearly independent and therefore are the bases of $\mathcal{M}_{\model}$.
      

\end{example}

Since we are working with linear matroids, there are some 
results that can help us compute bases and circuits.  First, in the 
setting of a linear matroid $\mathcal M$, a set $B$ is a basis if there is a way to reorder the columns of the defining matrix $M$ such that the columns indexed by $B$ are exactly the set of pivot columns. Thus, since the bases of the dual  matroid $\mathcal M ^*$ are the complements of the bases of  $\mathcal M$, a set $B^*$ is a basis of $\mathcal M^*$ if there is a way to reorder the columns of  $M$ such that the columns indexed by $B^*$ are exactly the non-pivot columns (i.e., the columns indexed by $B^*$ are in correspondence with the free variables). Finally, if ${\bf v}$ is a row vector of the reduced row-echelon form of $M$, then the columns corresponding to the support of ${\bf v}$ form a circuit of $\mathcal M^*$
\cite{oxley2006matroid}.  We summarize much of this information for the matroid $M_{\mathcal L}$, as follows.

\begin{lemma}\label{lem:RREF-circuit-and-non-pivots-basis}
Let $\mathcal{L}=(G,In,Out,Leak)$ be a strongly connected, linear compartmental model with at least one input.  
Let $c$ be the coefficient map, and let $S$ be a matrix obtained by reordering the columns of ${\rm Jac}(c)$. 
    \begin{enumerate}
        \item If ${\bf v}$ is a row vector of the reduced row-echelon form of $S$, then $C = \mathrm{supp}({\bf v})$ is a circuit of $\mathcal M_{\mathcal L}$.
        \item If $B$ is (the index set for) the complete set of non-pivot columns of $S$, then $B$ is a basis of $\mathcal M_{\mathcal L}$.
    \end{enumerate}
\end{lemma}

\subsection{Matroids and submodels} \label{sec:matroids-and-submodels}
We ask the question, {\em What happens to the matroid of a linear compartmental model when edges or leaks are removed?}  In this case, as we see in the following result, dependent sets of 
${\mathcal M}^*_{{\model}}$
remain dependent. 




\begin{proposition}[Remove edges and leaks] \label{prop:jacobian-operation}
Let ${\mathcal L}$ be a linear compartmental model with at least one input, and let $\widetilde{\mathcal L}$ be obtained from  ${\mathcal L}$ by removing some edges and/or leaks. Let $R =  \{ a_{ij} \ | \ (j,i) \in \mathcal{P}_{\widetilde{\mathcal L}} \smallsetminus \mathcal{P}_{\mathcal L} \}$ denote the parameters corresponding to the removed edges and/or leaks,   
and let 
    ${\mathcal M}_{\model} = (E_{\model}, \mathcal I_{\model}) $ 
    and 
    ${\mathcal M}_{\widetilde{\model}}=(E_{\widetilde{\model}}, \mathcal I_{\widetilde{\model}})$ 
    denote the matroids of $\mathcal L$ and $\widetilde{\mathcal L}$, respectively. Then the following hold:
    \begin{enumerate}
        \item The Jacobian matrix of the coefficient map $ c_{\widetilde{\mathcal L}}$ is obtained from the Jacobian matrix of  the coefficient map $c_{\mathcal L}$ by removing columns corresponding to the parameters in $R$
     and setting $a_{ij}=0$ for all $a_{ij} \in R$.
        \item 
        Every dependent set of the restriction of 
    ${\mathcal M}^*_{{\model}}$ to $E_{\widetilde{\mathcal L}}$ is also a dependent set of the matroid ${\mathcal M}^*_{\widetilde{\model}}$. 
    \end{enumerate}
\end{proposition}

\begin{proof} 

We can assume that both $\mathcal L$ and $\widetilde{\mathcal L}$ have the same number of compartments, so that the coefficient maps (arising from the input-output equations~\eqref{eq:io-det}) satisfy the following:
\[
c_{\widetilde{\mathcal L}} \quad = \quad c_{\mathcal L}|_{{a_{ij}}=0 ~ ~\forall~ a_{ij} \in R}~.
\]
The first part of the result
    follows readily from the fact that setting some parameters $a_{ij}=0$ commutes with taking the partial derivative with respect to some other parameter $a_{\ell m}$ (that is, $a_{\ell m} \neq a_{ij}$ for all $a_{ij} \in R$).  
The second part follows from the first part, along with the fact that linearly dependent columns of a matrix remain linearly dependent after setting some parameters to $0$.
\end{proof}



%

Our next result, which can be viewed as adding to Proposition~\ref{prop:discrepancy}, 
concerns adding inputs and outputs to an unidentifiable model $\model$.  The result states that, if the parameters in some basis of the matroid $\mathcal{M}_{\model}$ become identifiable, 
then in fact {\em all} parameters become identifiable.

\begin{lemma}[Adding inputs and outputs; identifiability of basis implies identifiability of all parameters]
    \label{lem:basis-identifiable}
    Let $\mathcal{L}=(G,In,Out,Leak)$ be a strongly connected, linear compartmental model with at least one input; and let $B$ be a basis of the matroid ${\mathcal M}_\model$ of $\model$.  Assume that $\mathcal{L'}:=(G,In',Out',Leak)$ is obtained from $\mathcal{L}$ by adding inputs and/or outputs (that is, $In \subseteq In'$ and $Out \subseteq Out'$). If every parameter in $B$ is a generically locally identifiable parameter of $\model'$, then every parameter of $\model'$ is generically locally identifiable (equivalently, the model $\model'$ is generically locally identifiable).
\end{lemma}

\begin{proof} Let $\mathcal L'$ be obtained by adding inputs and/or outputs to $\mathcal L$, and let $c'$ and $c$ denote the coefficient maps of $\mathcal L'$ and $\mathcal L$, respectively. 
By Proposition~\ref{prop:coeff-formula}, adding inputs and outputs preserves the existing coefficient
functions, so $c$ is simply a truncation of $c'$.  Thus, $\Jac(c)$ is a submatrix of
$\Jac(c')$ obtained by selecting rows.

Let $B$ be a basis of $\mathcal M_{\mathcal L} = ( E_{\mathcal L}, \mathcal I_{\mathcal L})$, and assume every $a_{ij} \in B$ is generically locally identifiable in~$\model'$.  
Reorder the columns of 
$\Jac(c)$ and $\Jac(c')$ 
so that the last $|B|$ columns are indexed by the parameters in $B$ (so, the first $|E_{\mathcal{L}}| - |B|$ columns correspond to $E_{\mathcal{L}} \smallsetminus B$).  
As $B$ is a basis of $\mathcal M_{\mathcal L}$, its complement $E_{\mathcal L} \smallsetminus B$ is a basis of $\mathcal M^*_{\mathcal L}$. Thus, 
by Lemma~\ref{lem:matroid-model-columns}, 
the first $|E_{\mathcal{L}}| - |B|$ columns of $\Jac(c)$ are linearly independent.  Now the fact that $\Jac(c)$ is obtained from $\Jac(c')$ by selecting rows, allows us to conclude that the first $|E_{\mathcal{L}}| - |B|$ columns of $\Jac(c')$ also are linearly independent.  So, 
by performing 
row operations on $\Jac(c')$, we obtain the reduced row-echelon form of $\Jac(c')$, which we call $J$, in which the upper-left $(|E_{\mathcal{L}}| - |B|) \times (|E_{\mathcal{L}}| - |B|)$ submatrix is the identity matrix, and all entries below this submatrix are $0$.  

Therefore, to show that $J$ has rank equal to $|E_{\mathcal{L}}|$, we need only show that we can further row-reduce to obtain an identity matrix as the lower-right $|B| \times |B|$ submatrix.  This follows readily from Proposition~\ref{prop:matroid-equivalence}, which tells us that, because every $a_{ij} \in B$ is generically locally identifiable in~$\model'$, we know that the vector $e_{ij}$ for every $a_{ij} \in B$ is in the rowspace of $\Jac(c')$ and thus in the rowspace of $J$.

We conclude that $J$ and thus $\Jac(c')$ has rank equal to  $|E_{\mathcal{L}}| = |E| + |Leak|$. Thus, 
by Lemma~\ref{lemma:rkjac}, $\mathcal L'$ is generically locally identifiable.  So, by Lemma~\ref{lem:model-iden-via-param},
every parameter of $\mathcal L'$ is generically locally identifiable. 
\end{proof}

\section{Results on decreasing discrepancy} \label{section:approach}

In this section, we prove results that underlie our approaches to
transforming an unidentifiable model into an identifiable one.  The main idea is to incrementally decrease the discrepancy by identifying individual parameters.  
We first show how to make edge parameters identifiable (Section~\ref{sec:edge}) 
and then explain why making all edge parameters identifiable automatically makes leak parameters also identifiable (Section~\ref{sec:edge-to-leak}).


\subsection{Decreasing discrepancy by identifying edge parameters}
\label{sec:edge}

Our first result (Proposition~\ref{prop:in-to-out}) shows how to change an unidentifiable edge parameter into an identifiable one by adding an input at its tail and an output at its tip.  We then extend this result to show how to form an identifiable sequence of parameters 
(see Proposition~\ref{proposition:path}).

\begin{proposition}[Input-to-output edge] \label{prop:in-to-out}
    Let $\mathcal L = (G, In, Out, Leak)$ be a strongly connected, linear compartmental model with at least one input.
    Let $j \to i$ be an edge of $G$.
    If the corresponding parameter, $a_{ij}$, is unidentifiable, then adding an input at compartment $j$ and an output at compartment $i$ renders the parameter $a_{ij}$ globally identifiable
    (more precisely, $a_{ij}$ is a globally identifiable
    parameter of $\mathcal L' = (G, In \cup \{ j\}, Out \cup \{i\}, Leak)$). Moreover, $\mathrm{discrep}(\mathcal L') < \mathrm{discrep} (\mathcal L)$.
\end{proposition}

\begin{proof}
    In the input-output equation~\eqref{eq:io-det} for $\model'$ that  corresponds to the output $y_j$, the 
    parameter $a_{ij}$ is the coefficient of 
    highest-order term in $u_i$ (this is due to Proposition~\ref{prop:coeff-formula}; for details see~\cite[Lemma 2.26]{mammmillary-model}).  Therefore, this parameter is globally identifiable in $\model'$ (but unidentifiable in $\model$).  We conclude, from Proposition~\ref{prop:discrepancy}, that $\mathrm{discrep}(\mathcal L') < \mathrm{discrep} (\mathcal L)$.
\end{proof}

\begin{example}[Model \#14, 
Example~\ref{ex:model-14-continued-again} continued]
    \label{ex:model-14-apply-prop}
We return to the model $\model=(G,In,Out,Leak)$ we call Model~\#14 (on the left-hand side of Figure~\ref{figure:model14}). Recall that $In=\{1\}$, $Out=\{1\}$, and $Leak=\{1,2\}$, and that the discrepancy is $2$ and every parameter of $\model$ is unidentifiable.  Following Proposition~\ref{prop:in-to-out}, we can make the edge $1 \to 2$ identifiable by adding an output at compartment~$2$ (there is already an input at compartment~$1$).  In the resulting model $\model'$, shown on the right-hand side of Figure~\ref{figure:model14}, it turns out that the discrepancy is $0$ (see the supplementary file) and thus $\model'$ is generically locally identifiable.
\end{example}

\begin{proposition}[Edge appended to a path] \label{proposition:path}
    Let $\mathcal L = (G, In, Out, Leak)$ be a strongly connected, linear compartmental model with at least one input. 
    Let $P=\{i_1 \to i_2 \to \dots \to i_{m+1}\}$ be a directed path in $\model$.
    Assume that there is an input in compartment $i_1$ (i.e., $i_1 \in In$).
    Assume also that the parameters $a_{i_m,i_{m-1}}$, $a_{i_{m-1},i_{m-2}},\dots, a_{i_{2},i_{1}}$ 
    are generically locally identifiable, but the parameter $a_{i_{m+1},i_{m}}$ is unidentifiable.  If 
    $P$ 
    is the only directed path in $G$
    from $i_1$ to $i_{m+1}$
    of length $\leq m$, then adding an output at compartment $i_{m+1}$ renders the parameter $a_{i_{m+1},i_{m}}$ generically locally  identifiable (that is, $a_{i_{m+1},i_{m}}$ is a generically locally identifiable parameter of $\mathcal L' := (G, In, Out \cup \{i_{m+1}\}, Leak)$) and, moreover, $\mathrm{discrep}(\mathcal L') < \mathrm{discrep} (\mathcal L)$.  
\end{proposition}

\begin{proof}
    Consider the input-output equation~\eqref{eq:io-det} for $\model'$ that corresponds to the output in compartment $i_{m+1}$.  In this input-output equation, the coefficient of the highest-order term in $u_{i_1}$ (which exists, as $u_{i_1} \in In$) is a sum over all shortest directed paths from $i_1$ to $i_{m+1}$
    (this follows from Proposition~\ref{prop:coeff-formula}; for details, see~\cite[Proposition 5.3]{MSE}).
     By assumption, the path $P$ is the only directed path of length $\leq m$ from $i_1$ to $i_{m+1}$, so 
    the coefficient of the highest-order term in $u_{i_1}$
    is
    the monomial $g:=a_{i_{m+1},i_m}a_{i_m,i_{m-1}} \dotsm a_{i_{2},i_{1}}$. Next, the last parameter, $a_{i_{m+1},i_{m}}$, is obtained by dividing the monomial $g$ by the product of the $m-1$ parameters $a_{i_m,i_{m-1}},a_{i_{m-1},i_{m-2}}$, $\dots$, $a_{i_{2},i_{1}}$, each of which is generically locally identifiable.  We conclude that the last parameter, $a_{i_{m+1},i_{m}}$, is also generically locally identifiable.  
    Finally, as $a_{i_{m+1},i_{m}}$ is generically locally identifiable in $\model'$ but unidentifiable in $\model$, Proposition~\ref{prop:discrepancy} implies that
    $\mathrm{discrep}(\mathcal L') < \mathrm{discrep} (\mathcal L)$.
\end{proof}

\subsection{From edge parameters to leak parameters}
\label{sec:edge-to-leak}

The previous subsection concerned making edge parameters identifiable, and in this subsection we prove that once all edge parameters are rendered identifiable, the leak parameters are automatically  identifiable as well (Corollary~\ref{cor:leaks-for-free}).  To prove that result, we need the following theorem:

\begin{theorem}[Existence of basis of edges] \label{thm:noleakcircuits}
Let $\model = (G,In, Out, Leak)$ be a strongly connected, linear compartmental model 
with at least one input 
    and
at least one leak.  Let $\mathcal{M}_{\model}$ denote the matroid of $\model$. 
Then the following hold:
\begin{enumerate}
    \item there exists a basis of $\mathcal M_{\mathcal L}$ 
that 
contains only edge parameters, and
    \item
    if $a_{0\ell}$ is an unidentifiable leak parameter, then there exists a circuit 
    %
    of $\mathcal{M}_{\model}$
    that contains 
    $a_{0\ell}$ and also contains 
    at least one edge parameter.
\end{enumerate}
%
\end{theorem}

\begin{proof}

    Let $n$ denote the number of compartments of $\model$ (i.e., $n=\lvert V \rvert$, where $G=(V,E)$).
    The model $\model$ has at least one leak, so we relabel compartments, if necessary, so that there is a leak in compartment-$n$ (with leak parameter $a_{0n}$).
    Next, as $G$ is strongly connected, 
    Lemma~\ref{lemma:incomingtree} implies that there is a spanning directed-tree subgraph $T$ of $G$ that is directed toward compartment-$n$.  Let $1\to i_1$, $2 \to i_2$, $\dots$, $(n-1) \to i_{n-1}$ denote the $n-1$ edges of $T$.  Thus, the corresponding parameters are 
    $b_1 := a_{i_1, 1 },~
    b_2 := a_{i_2, 2},~
    \dots , ~
    b_{n-1} := a_{i_{n-1},n-1}$.

    
    Let $c$ denote the coefficient map of $\mathcal{L}$, and assume that the first $n$ coefficients in $c$ 
    are ``left-hand side'' coefficients; more precisely, 
    using the notation in~\eqref{eq:eq:i-o-c-and-d}, these 
    first $n$ coefficients are $c_0,c_1,\dots,c_{n-1}$.
    Consider the
    Jacobian matrix ${\rm Jac}(c)$ of $c$, where the first 
    column corresponds to the leak parameter
    $a_{0n}$,
    and the next $n-1$ columns correspond to the edge parameters $ b_1,b_2,\dots,b_{n-1}$ of the tree $T$.
    Our first goal is to show that the columns of ${\rm Jac}(c)$ that correspond to the leak parameters form a linearly independent set.
    
    Let $J$ denote the matrix obtained from ${\rm Jac}(c)$ by setting to $0$ all parameters of $\mathcal{L}$ except the parameters 
    $a_{0n}$ and $ b_1,b_2,\dots,b_{n-1}$:
    \[
    J~:=~ {\rm Jac}(c)|_{a_{\ell m}=0 {\rm~for~all~}(\ell,m) \notin \{(0,n),(i_1,1),(i_2,2),\dots,(i_{n-1},n-1)\}}
    \]

    We make the following claim about the upper-left $n \times n$ submatrix of $J$, which we denote by $J[n,n]$:

    \noindent
    {\bf Claim 1:} $J[n,n]$ has rank $n$.

    To prove this claim, we first use Proposition~\ref{prop:jacobian-operation} to see that $J[n,n]$ is the Jacobian matrix of the left-hand side coefficients of the submodel $\widetilde{\mathcal L}:=(T,In,Out,\{n\})$:
    \begin{align}
        \label{eq:jacobian-submodel-proof}
    J[n,n]~=~{\rm Jac}(\widetilde{c}_0,\widetilde{c}_1,\dots, \widetilde{c}_{n-1})~,
    \end{align}
    where $\widetilde{c}_0,\widetilde{c}_1,\dots, \widetilde{c}_{n-1}$ denote the left-hand side coefficients of $\widetilde{\mathcal L}$.  Next, by 
    Proposition~\ref{prop:coeff-formula},
    each coefficient $\widetilde{c}_i$ is the sum over spanning incoming forests of $T$ with $n-i$ edges. However, $T$ is itself a spanning incoming forest; so, every spanning subgraph of $T$ is a spanning incoming forest.  We conclude that 
    $\widetilde{c}_i$ is the elementary symmetric polynomial 
    (of size $n-i$)
    in the $n$ parameters  
    $a_{0n}$ and $b_1,b_2,\dots,b_{n-1}$.  These elementary symmetric polynomials $\widetilde{c}_0,\widetilde{c}_1,\dots, \widetilde{c}_{n-1}$ are algebraically independent~\cite[Lemmas 2.18 and 2.26(1)]{cycle-cat}, so their resulting Jacobian matrix 
    (shown in~\eqref{eq:jacobian-submodel-proof}) is full rank~\cite[Theorem~2.2]{ER}.  So, the claim holds.

    Let $J[n,-]$ denote the matrix formed by the first $n$ rows of $J$.  Consider the following claim:

    \noindent
    {\bf Claim 2:}
    If $\ell \in Leak$, with $\ell \neq n$, then the column of $J[n,-]$ that corresponds to the 
    leak $a_{0 \ell}$ is identical to the column that corresponds to the edge parameter $b_{\ell}$ (which labels the edge $\ell \to i_{\ell}$).  
    
    To prove this claim, we first use the description of the $\widetilde{c}_i$'s in the previous paragraph to conclude that each entry in 
    the column corresponding to $b_{\ell}$ is a sum over elementary symmetric polynomials in $\{a_{0n}\} \cup \{b_1,b_2,\dots, b_n\} \smallsetminus \{b_{\ell}\}$.  It is now straightforward to use Proposition~\ref{prop:coeff-formula} to see that  
    the column corresponding to $a_{0 \ell}$ is exactly the same as the column corresponding to $b_{\ell}$.  Our claim therefore holds.

    Claims 1 and~2 together imply that the leak-parameter columns of $J[n,-]$ form a linearly independent set.  Next, as $J[n,-]$ consists of the first $n$ rows of $J$, the leak-parameter columns of the full matrix $J$ must also be linearly independent.  Finally, as $J$ is obtained from the Jacobian matrix ${\rm Jac}(c)$ by setting some parameters to zero, we conclude that the leak-parameter columns of ${\rm Jac}(c)$ are linearly independent.

    Next, as the leak-parameter columns of ${\rm Jac}(c)$ are linearly independent, Lemma~\ref{lem:matroid-model-columns} implies that the set of all leak parameters is an independent set of $\mathcal M^*_{\mathcal L}$.  
    This set can be extended to a basis $B$ of $\mathcal M^*_{\mathcal L}$; and since the bases of $\mathcal M^*_{\mathcal L}$ are complements of bases of $\mathcal M_{\mathcal L}$, 
    the set $E_{\model} \smallsetminus B$ is a basis of $\mathcal M_{\mathcal L}$ that contains only edge parameters.  This completes the proof of part~1.

    For part~2, we begin by considering an unidentifiable leak parameter. By relabeling if necessary, we can assume that this leak is in compartment-$n$ (with parameter $a_{0n}$). As in the proof of part~1 above, 
    we assume that 
    the first column of $\Jac (c)$ corresponds to $a_{0n}$, and we have already shown that the columns corresponding to leaks are linearly independent.     
    Now,
     as $a_{0n}$ is unidentifiable, Lemma~\ref{lem:identifiable-function} implies that the first row ${\bf v}$ of the reduced row-echelon form of $\Jac (c)$ cannot be a unit vector,   
    so there must be nonzero entry in ${\bf v}$ in addition to the entry in the first column.  Since the columns corresponding to the leak parameters are linearly independent, this nonzero entry must correspond to a column indexed by an edge parameter.  Thus, by Lemma~\ref{lem:RREF-circuit-and-non-pivots-basis}(1), ${\rm supp}({\bf v})$ is a circuit of 
    {\color{red} $\mathcal M_{\mathcal L}$}   that contains both $a_{0n}$ and an edge parameter.  
    %
\end{proof}

Next, we use Theorem~\ref{thm:noleakcircuits} to show that, by 
identifying all edges, we also identify all leaks.
\begin{corollary}[Identifiable edges imply identifiable leaks]
    \label{cor:leaks-for-free}
Let $\model = (G,In, Out, Leak)$ be a strongly connected, linear compartmental model with at least one input.  If every edge parameter of $\model$ is generically locally identifiable, then every leak parameter of $\model$ is also generically locally identifiable and so the model $\model$ is generically locally identifiable.
\end{corollary}

\begin{proof}
    Assume that every edge parameter of $\model$ is 
    generically locally 
    identifiable.  This implies, by Proposition~\ref{prop:matroid-equivalence}, that bases of the matroid $M_{\model}$ do {\em not} contain edge parameters.  However, by Theorem~\ref{thm:noleakcircuits}, there exists a basis $B$ of $M_{\model}$ that contains only edge parameters.  We conclude that $B= \varnothing$ and so (by definition) the rank of $M_{\model}$ is $0$.   Proposition~\ref{prop:discrep-0} now implies
    that the model $\model$ is generically locally identifiable and that every parameter is generically locally identifiable.
\end{proof}

In the next section, we will present algorithms that add inputs and outputs to an unidentifiable model in order to make it identifiable.  
One strategy we will use is based on Proposition~\ref{prop:in-to-out}: starting from an unidentifiable edge $i \to j$, we add an input at $i$ and an output at $j$, which results in the edge becoming identifiable.  Corollary~\ref{cor:leaks-for-free} tells us that, by repeating this procedure, eventually the model will become identifiable.  It is natural to ask how many times we must do this procedure.  
An upper bound on this number, as seen in the following result, is the model's discrepancy.

\begin{proposition}[Discrepancy bounds number of edges to identify]
    \label{prop:num-of-edges}
Let $\model = (G,In, Out, Leak)$ be a strongly connected, linear compartmental model with at least one input, 
    If $d:=\discrep(\model) \geq 1$, there exist $d$ edges $i_1 \to j_1$, $i_2 \to j_2, \dots $, $i_d \to j_d$  
such that adding inputs at $i_1,i_2,\dots, i_d$ and outputs at $j_1,j_2,\dots, j_d$ makes the model identifiable; 
more precisely, the following model is generically locally identifiable:
\[
(G, ~ In  \cup \{i_1,i_2,\dots, i_d\}, ~ Out \cup \{ j_1,j_2,\dots, j_d\}, ~ Leak)~.
\]
\end{proposition}

\begin{proof}
Assume $d:=\discrep(\model) \geq 1$.  Then, by Proposition~\ref{prop:discrep-0}, there exists an unidentifiable parameter.  By  
Corollary~\ref{cor:leaks-for-free}, the unidentifiable parameters can not all be leak parameters, so some edge 
$i_1 \to j_1$ (with parameter $a_{j_1,i_1}$) is unidentifiable.  Add an input at $i_1$ and output at $j_1$.  By Proposition~\ref{prop:in-to-out}, the parameter $a_{j_1,i_1}$ is identifiable in the resulting model.  Hence, by Proposition~\ref{prop:discrepancy}, the discrepancy has dropped by at least $1$.  Thus, by iteratively performing this procedure at most $d$ times (in total), we obtain a final model with discrepancy $0$ which means (by Proposition~\ref{prop:discrep-0}) that it is generically locally identifiable.
\end{proof}

The idea behind the proof of Proposition~\ref{prop:num-of-edges} is that 
when we have an unidentifiable edge $i \to j$,
by adding an input at $i$ and an output at $j$, we decrease the discrepancy by at least $1$.  This decrease can be strictly greater than $1$; indeed, we saw an example earlier in which this decrease was $2$ (Example~\ref{ex:model-14-apply-prop}).

\section{Algorithm to achieve identifiability step-by-step}
\label{section:algorithms}

In this section, we use the results in the prior section to construct an algorithm that decreases discrepancy by adding an output and possibly also an input.  Specifically, 
Algorithm~\ref{alg:addinout}
proceeds by starting at an input vertex, and then attempts to find an unidentifiable edge that is distance-0 away, then distance-1 away, and so on; the first such edge  $i \to j$ is then made identifiable via an output at $j$ and/or an input at $i$.   

\begin{algorithm} 
\caption{Adding one input and/or output to decrease discrepancy}
\label{alg:addinout}
    \hspace*{\algorithmicindent}{\textbf{Input:}}   strongly connected, linear compartmental model $\mathcal{L}=(G,In,Out,Leak)$ with at least one input and discrepancy $D \geq 1$ \\
    \hspace*{\algorithmicindent}{\textbf{Output:}} $(In',Out')$ with $In' \supseteq In$ and $Out' \supseteq Out$, such that 
    $\mathcal{L'}:=(G,In',Out',Leak)$ has
    discrepancy~$\leq D-1$
\begin{algorithmic}[1] 
    \STATE Apply Procedure~\ref{proc:idlist} to find all unidentifiable parameters of $\model$.
    \STATE Initialize $In':=In$ and $Out':=Out$.
    \STATE Pick an input compartment $j$, and then look at all outgoing edges from compartment $j$.  
        \IF{at least one of these outgoing edges $a_{kj}$ is unidentifiable,}
                \STATE Update $Out':=Out' \cup \{k\}$ 
                \RETURN $(In,Out')$  
        \ELSE
            \STATE
            all edges leaving compartment $j$ are identifiable. Initialize $L:=2$. 
            \WHILE{$L>0$}
            \STATE 
            Consider all outgoing directed paths of length $L$ from the input in compartment $j$.
            \IF {there is an unidentifiable edge $a_{k \ell}$ along a directed path of length $L$ from compartment $j$}
                \STATE Update $Out':=Out' \cup \{k\}$ 
            \IF{there is only one directed path of length $\leq L$ from  compartment $j$ to  compartment $k$,}
            \RETURN $(In,Out')$ 
            \ELSE 
            \STATE There are multiple directed paths of length $\leq L$ from input in $j$ to output in $k$. Test if the added output decreases the discrepancy (i.e., whether ${\rm discrep}(G,In,Out',Leak)<D$). 
            \IF {it did not decrease discrepancy,}
                \STATE Update $In':=In' \cup \{\ell \}$  
                \RETURN $(In',Out')$ 
            \ELSE
            \STATE
            It did decrease discrepancy. 
            \RETURN $(In,Out')$ 
            \ENDIF
            \ENDIF
            \ELSE 
            \STATE Update $L:=L+1$.
             \ENDIF
             \ENDWHILE
             \ENDIF
        \end{algorithmic}
\end{algorithm}

\begin{proposition} [Correctness of Algorithm~\ref{alg:addinout}]
\label{prop:add-in-out}
 Let  $\mathcal L =(G, In, Out, Leak)$ be a strongly connected, linear compartmental model with at least one input.
 If $\mathrm{discrep}(\mathcal L)\geq 1$, 
    then Algorithm~\ref{alg:addinout} 
    terminates,
    adds one output and at most one input, and results in a model with discrepancy $\leq \mathrm{discrep}(\mathcal L) - 1$.
\end{proposition}

\begin{proof}
    Theorem~\ref{thm:noleakcircuits} ensures that at least one of the unidentifiable parameters is an edge parameter, so Algorithm~\ref{alg:addinout} eventually encounters an unidentifiable edge parameter (here we use the fact that $G$ is strongly connected). 
    Let $i \to k$ denote  the first unidentifiable edge that the algorithm encounters.  
    If there is a unique directed path from the chosen input (denoted by $j$ in the algorithm) to $k$, then adding an output at $k$, as described in the algorithm, decreases the discrepancy (by Proposition~\ref{proposition:path}). 
    Otherwise, the discrepancy is guaranteed to decrease by a direct check or by adding one input and one output (and using Proposition~\ref{prop:in-to-out}).    
    Finally, it is straightforward from the description of the algorithm and the above analyses that exactly one output is added and at most one input.  
\end{proof}

The following result, which follows readily from 
Propositions~\ref{lem:discrep-0} and~\ref{prop:add-in-out}, states that by applying Algorithm~\ref{alg:addinout} repeatedly, we obtain an identifiable model.

\begin{corollary}[Applying Algorithm~\ref{alg:addinout} repeatedly to achieve identifiability]
    \label{cor:algorithm-add-in-out}
Let $\mathcal L =(G, In, Out, Leak)$ be a strongly connected, linear compartmental model with at least one input.  If $\mathrm{discrep}(\mathcal L)\geq 1$, 
    then applying Algorithm~\ref{alg:addinout} repeatedly, up to $\mathrm{discrep}(\mathcal L)$ times, yields a model with discrepancy zero (equivalently, a model that is generically locally identifiable).
    \end{corollary}

Next, we illustrate Corollary~\ref{cor:algorithm-add-in-out} through three examples.  All three examples present models with discrepancy $2$, so Corollary~\ref{cor:algorithm-add-in-out} tells us that we need to apply Algorithm~\ref{alg:addinout} at most twice.  However, in the first example, we will see that we need only apply the algorithm once.  For more details behind these examples, we refer the reader to our supplementary file.

\begin{example}[Model~\#14, Example~\ref{ex:model-14-apply-prop} continued]
\label{ex:model-14-apply-algor-1}
    We revisit Model~\#14 (on the left-hand side of Figure~\ref{figure:model14}), in which $In=\{1\}$, $Out=\{1\}$, and $Leak=\{1,2\}$.  Recall that the discrepancy is $2$ and that every parameter is unidentifiable.  
    Therefore, the first unidentifiable edge that Algorithm~\ref{alg:addinout} detects is the edge $1 \to 2$.  Accordingly, the algorithm adds an output to compartment $2$ (and then terminates), which yields the model on the right-hand side of Figure~\ref{figure:model14}.  Recall from Example~\ref{ex:model-14-apply-prop} that this new model is generically locally identifiable 
    and thus has discrepancy $0$.
\end{example}

\begin{example}[Model \#12, 
Example~\ref{ex:model-12-params-iden} continued] \label{ex:model-12-apply-algorithm-1}
    Let $\model=(G,In,Out,Leak)$ denote Model~\#12 (on the left-hand side of Figure~\ref{figure:model12}), in which $In=\{1\}$, $Out=\{1\}$, and $Leak=\{1,2,3\}$. 
    Recall that $\model$ has discrepancy 2 and that every parameter is unidentifiable.  
    The first unidentifiable edge that Algorithm~\ref{alg:addinout} encounters is the edge $1 \to 2$, so we add an output to compartment $2$. 
    The resulting model, which we denote by $\model'$, 
    was analyzed earlier in Examples~\ref{ex:model-12+out-at-2} and~\ref{ex:model-12+out-at-2=continued} and is shown on the right-hand side of Figure~\ref{figure:model12}.
    Recall that $\model'$ has discrepancy~$1$  
    and the set of unidentifiable parameters is
    $\{ a_{02},a_{03},a_{13},a_{32} \}$.
    
    Now we apply Algorithm~\ref{alg:addinout} to $\model'$.  
    This time, the first unidentifiable edge the algorithm encounters is the edge $2 \to 3$, so we
    add an output to compartment 3. It turns out that 
    the resulting model has discrepancy $0$,
    so the algorithm terminates (without adding an input).
\end{example}

\begin{example}[$5$-compartment model, Example~\ref{example:5compwout} continued]
\label{example:5comp}
We revisit the model 
    $\model=(G,In,Out,Leak)$ on the left-hand side of 
    Figure~\ref{figure:5comp}, 
    in which $In=\{1\}$, $Out=\{5\}$, and $Leak=\{1\}$.
    Recall that the discrepancy is 2 and that none of the parameters is identifiable.
    Thus, following Algorithm~\ref{alg:addinout}, we add an output to compartment 2, which results in the model 
    on the right-hand side of 
    Figure~\ref{figure:5comp}.  
    This new model, which we call $\model'$, has discrepancy $1$ and its set of unidentifiable parameters is $\{a_{32},a_{42},a_{43},a_{34},a_{54}\}$.  

    Next, we apply Algorithm~\ref{alg:addinout} to $\model'$.  This time, the first unidentifiable edge that the algorithm encounters is either $2\to 3$ or $2 \to 4$.  Accordingly, the algorithm adds an output at compartment $3$ or at $4$.      
        Either case decreases the discrepancy to $0$ 
    and thus makes the model generically locally identifiable.
\end{example}

\section{Algorithms to achieve identifiability in one step}
\label{section:onestep}

In the previous section, we took a sequential approach to adding inputs or outputs, applying Algorithm~\ref{alg:addinout} repeatedly and checking 
at each step whether the model has become identifiable.  
In contrast, the three algorithms in this section achieve identifiability in a single step, that is, they 
that take as input an unidentifiable model and then produce as output a model that is identifiable.

Our first strategy (Algorithm~\ref{alg:naive} below) is based on Proposition~\ref{prop:in-to-out}: it adds an input and an ouput for every unidentifiable edge parameter.  
This is a naive approach that generally is overkill, in that it typically adds more inputs and outputs than are necessary.

\begin{algorithm} 
\caption{Adding inputs and outputs naively to achieve identifiability}
\label{alg:naive}
    \hspace*{\algorithmicindent}{\textbf{Input:}}   strongly connected, linear compartmental model $\mathcal{L}=(G,In,Out,Leak)$ with at least one input and discrepancy $D \geq 1$ \\
    \hspace*{\algorithmicindent}{\textbf{Output:}} $(In',Out')$ with $In' \supseteq In$ and $Out' \supseteq Out$, such that 
    $\mathcal{L'}:=(G,In',Out',Leak)$ has
    discrepancy~$0$
\begin{algorithmic}[1] 
    \STATE Initialize $In':=In$ and $Out':=Out$.
    \STATE Apply Procedure~\ref{proc:idlist} to find all unidentifiable parameters. 
    \FOR{each unidentifiable parameter $a_{ij}$ that is an edge parameter,}
    \STATE Update $In':=In' \cup \{j\}$ and 
        $Out':=Out' \cup \{i\}$
    \ENDFOR
            \RETURN $(In',Out')$
        \end{algorithmic}
\end{algorithm}

\begin{proposition}[Correctness of Algorithm~\ref{alg:naive}]
Let $\mathcal L =(G, In, Out, Leak)$ be a strongly connected, linear compartmental model with at least one input.  If $\mathrm{discrep}(\mathcal L)\geq 1$, 
    then applying Algorithm~\ref{alg:naive} results in a model with discrepancy $0$ (equivalently, a model that is generically locally identifiable model).
\end{proposition}

\begin{proof}
Let $\mathcal{L}':= (G,In', Out', Leak)$, where $(In',Out')$ is the output of Algorithm~\ref{alg:naive}. 
By Proposition~\ref{prop:discrep-0}, it suffices to show that every parameter of $\mathcal{L}'$ is generically locally identifiable. 
First, by Proposition~\ref{prop:discrepancy}, identifiable parameters of $\mathcal{L}$ stay identifiable when inputs and/or outputs are added.
Next, consider an edge parameter $a_{ij}$ that is unidentifiable in $\mathcal{L}$.  This parameter labels the edge from $j$ to $i$, and the algorithm adds an input at $j$ and an output at $i$. Thus, by 
            Proposition~\ref{prop:in-to-out}, the parameter $a_{ij}$ is  generically locally identifiable in $\mathcal{L}'$.
Finally, as every edge parameter of $\mathcal{L}'$ is generically locally identifiable, the same is true of every leak parameter (by Corollary~\ref{cor:leaks-for-free}).
\end{proof}


\begin{example} [$5$-compartment model, 
Example~\ref{example:5comp} continued] 
\label{ex:5-compartment-alg-2}
Let $\model$ denote the $5$-compartment model on the left-hand side of Figure~\ref{figure:5comp}.  
Recall that every parameter is unidentifiable.  Thus, we add inputs at all compartments (except compartment $1$ which already already has one)
and output at all compartments (except compartment $5$ which already has one).
\end{example}

\begin{example} [$5$-compartment model plus output at $2$, 
Example~\ref{ex:5-compartment-alg-2} continued] 
\label{ex:5-compartment-plus-out-alg-2}
Let $\model'$ denote the model on the right-hand side of Figure~\ref{figure:5comp}.  
In Example~\ref{example:5comp}, we applied Algorithm~\ref{alg:addinout} to $\model'$ which resulted in adding a single output at compartment $3$ or $4$.  If we instead apply Algorithm~\ref{alg:naive} to $\model'$, then 
we must add an input at compartment $j$ and an output at compartment $i$ for each unidentifiable edge parameter $a_{ij}$.  As the set of unidentifiable parameters is $\{a_{32},a_{42},a_{43},a_{34},a_{54}\}$ and $\model'$ already has outputs at 2 and 5, the algorithm adds inputs at compartments $2,3,4$ and outputs at compartments $3,4$. 
\end{example}

As mentioned earlier, Algorithm~\ref{alg:naive} often adds too many inputs and outputs.  
Therefore, we present two algorithms that generally add fewer inputs and outputs.  Our first approach is to stop adding inputs and outputs when the discrepancy reaches 0. Accordingly, Algorithm~\ref{alg:updatednaive} is obtained from Algorithm~\ref{alg:naive} by adding a step (underlined and shown in color) that checks the discrepancy after each edge is rendered identifiable.

\begin{algorithm} 
\caption{Adding inputs and outputs (less naively) to achieve identifiability}
\label{alg:updatednaive}
    \hspace*{\algorithmicindent}{\textbf{Input:}}   strongly connected, linear compartmental model $\mathcal{L}=(G,In,Out,Leak)$ with at least one input and discrepancy $D \geq 1$ \\
    \hspace*{\algorithmicindent}{\textbf{Output:}} $(In',Out')$ with $In' \supseteq In$ and $Out' \supseteq Out$, such that 
    $\mathcal{L'}:=(G,In',Out',Leak)$ has
    discrepancy~$0$
\begin{algorithmic}[1] 
    \STATE Initialize $In':=In$ and $Out':=Out$.
    \STATE Apply Procedure~\ref{proc:idlist} to find all unidentifiable parameters of $\model$. 
    \FOR{each unidentifiable parameter $a_{ij}$ that is an edge parameter,}
    \STATE Update $In':=In' \cup \{j\}$ and 
        $Out':=Out' \cup \{i\}$
    \STATE {{\color{teal}\uline{If $(G,In',Out',Leak)$ has discrepancy zero, then {\bf return} $(In',Out')$}}} 
    \ENDFOR
            \RETURN $(In',Out')$
        \end{algorithmic}
\end{algorithm}

\begin{example}[$5$-compartment model, 
Example~\ref{ex:5-compartment-plus-out-alg-2} continued]
\label{ex:5-compartment-alg-3}
We revisit the $5$-compartment model on the left-hand side of Figure~\ref{figure:5comp}, in which $In=\{1\}$, $Out=\{5\}$, $Leak=\{1\}$, and every parameter is unidentifiable.   
    We apply Algorithm~\ref{alg:updatednaive} with the following ordering of the edges: $\{a_{21},a_{32},a_{43},a_{54},a_{15},a_{42},a_{52},a_{34},a_{35}\}$.  
    First, for the edge $a_{21}$, the algorithm adds an output at compartment $2$, resulting in the model on the right-hand side of Figure~\ref{figure:5comp}.  In this new model, $a_{32}$ is still unidentifiable, so the algorithm now adds an input at $2$ and an output at $3$.  The resulting model has discrepancy $0$, so the algorithm terminates.
\end{example}

\begin{example}[Model \#14, 
Example~\ref{ex:model-14-apply-algor-1} continued] 
\label{ex:model-14-apply-algor-updated}
We return to Model~\#14 (on the left-hand side of Figure~\ref{figure:model14}), which has $In=\{1\}$, $Out=\{1\}$, and $Leak=\{1,2\}$.  Recall that every parameter is unidentifiable.  
 The set of edge parameters is as follows: $\{a_{21},a_{32},a_{23},a_{13}\}$. 
    If we apply Algorithm~\ref{alg:updatednaive} beginning with the parameter $a_{21}$, then we add an output at compartment 2, 
    which yields a discrepancy-$0$ model (as in Example~\ref{ex:model-14-apply-algor-1}) and so the algorithm terminates.
\end{example}

\begin{example}[Model~\#12, Example~\ref{ex:model-12-apply-algorithm-1} continued]
\label{ex:model-12-apply-alg-3}
    Recall that Model~\#12 (on the left-hand side of Figure~\ref{figure:model12}), has $In=\{1\}$, $Out=\{1\}$, and $Leak=\{1,2,3\}$, and that the discrepancy is $2$ and every parameter is unidentifiable.  
    We apply Algorithm~\ref{alg:updatednaive} with the following ordering of the edge parameters: $\{a_{12},a_{21},a_{32},a_{13}\}$.  
    We begin with $a_{12}$: we add an input at $2$ (an output at $1$ already exists), 
    and the resulting model has discrepancy $1$. Thus, the algorithm proceeds to $a_{21}$: we additionally add an output at $2$ (an input at $1$ already exists), and we obtain a model  which again has discrepancy $1$.  We therefore move on to $a_{32}$, adding an output at $3$ (an input at $2$ already exists). This model has discrepancy $0$ and so the algorithm terminates.  In summary, the algorithm adds an input at $2$ and outputs at $2$ and $3$.
\end{example}

In Example~\ref{ex:model-12-apply-alg-3}, 
we added inputs and/or outputs to identify $3$ edge parameters, namely, $a_{12},a_{21},a_{32}$.  However, we saw that identifying $a_{21}$ (after identifying $a_{12}$) did not further decrease the discrepancy.  Also, as the model has discrepancy $2$, Proposition~\ref{prop:num-of-edges} tells that there is a choice of only two edge parameters (rather than three), such that adding inputs and/or output for these edges will result in a zero-discrepancy model.  
Algorithm~\ref{alg:naive} tells us how to make this choice in general: these edges should form a basis of the matroid of the model.  Indeed, the problem in Example~\ref{ex:model-12-apply-alg-3} is that $a_{12}$ and $a_{21}$ are contained in a circuit and therefore identifying one of these parameters also identifies the other one, so attempting to identify the second one after the first does not decrease the discrepancy.

\begin{algorithm} 
\caption{Adding inputs and outputs for the edges in a basis of the dual matroid}
\label{alg:onestep-matroid}
    \hspace*{\algorithmicindent}{\textbf{Input:}}   strongly connected, linear compartmental model $\mathcal{L}=(G,In,Out,Leak)$ with at least one input and discrepancy $\geq 1$ \\
    \hspace*{\algorithmicindent}{\textbf{Output:}} $(In',Out')$ with $In' \supseteq In$ and $Out' \supseteq Out$, such that 
    $\mathcal{L'}:=(G,In',Out',Leak)$ has
    discrepancy~$0$
\begin{algorithmic}[1] 
    \STATE Initialize $In':=In$ and $Out':=Out$.
    \STATE Compute the bases of the matroid  $M_{\mathcal L}$.
     \STATE Pick one basis $B$ that contains only edge parameters (i.e., contains no leak parameters).
        \FOR{each parameter $a_{ji} \in B$,}
        \STATE
        $In':=In' \cup \{i\}$ and 
        $Out':=Out' \cup \{j\}$. 
        \ENDFOR
            \RETURN $(In',Out')$
        \end{algorithmic}
\end{algorithm}

\begin{proposition}[Correctness of Algorithm~\ref{alg:onestep-matroid}]
    \label{prop:matroid-alg-correct}
    Let $\mathcal L =(G, In, Out, Leak)$ be a strongly connected, linear compartmental model with at least one input.  If $\mathrm{discrep}(\mathcal L)\geq 1$, 
    then applying Algorithm~\ref{alg:onestep-matroid} 
    adds at most $2 \cdot \mathrm{discrep}(\mathcal L)$ inputs and outputs, and the resulting model has discrepancy $0$ (equivalently, is generically locally identifiable).
\end{proposition}

\begin{proof}
Let $\mathcal{L}':= (G,In', Out', Leak)$, where $(In',Out')$ is the output of Algorithm~\ref{alg:onestep-matroid}. 
First, in light of line~3 of the algorithm, we must explain why there exists a basis $B$ of $M_{\mathcal{L}}$ that contains only edge parameters.  Indeed, the existence of such a basis follows from Theorem~\ref{thm:noleakcircuits}.

Next, by definition, ${\rm rank}(\mathcal{M}_{\model}) = \lvert B \rvert $, so by Proposition~\ref{lem:formula-discrep}, 
$ \mathrm{discrep}(\mathcal L)=|B|$.  Also, Algorithm~\ref{alg:onestep-matroid} adds at most one input and at most one output for each element of $B$. Thus, the total number of added inputs and outputs is at most $2 \cdot \mathrm{discrep}(\mathcal L)$.

Finally, we must show that $\mathcal{L}'$ has discrepancy $0$.  By Proposition~\ref{prop:discrep-0}, this is equivalent to showing that every parameter is generically locally identifiable.  We begin with edge parameters in the basis $B$.  If $a_{ji}$  is an edge parameter  in $ B$,  then the algorithm adds $i$ to $In'$ and $j$ to $Out'$, so 
Propositions~\ref{prop:in-to-out} 
and~\ref{prop:discrepancy}
together imply that 
$a_{ji}$
 is generically locally identifiable in $\mathcal{L}'$.  Thus, every parameter in $B$ is 
 generically locally identifiable in $\mathcal{L}'$. Hence, by Lemma~\ref{lem:basis-identifiable}, every parameter of $\mathcal{L}'$ is generically locally identifiable. 
\end{proof}

\begin{example}[Model~\#12, Example~\ref{ex:model-12-apply-alg-3} continued] \label{ex:show-m2-code}  
    We apply Algorithm~\ref{alg:onestep-matroid} to Model~\#12 (on the left-hand side of Figure~\ref{figure:model12}) which we recall has $In=\{1\}$, $Out=\{1\}$, and $Leak=\{1,2,3\}$.
     Recall that the bases of the matroid were shown earlier, in~\eqref{eq:bases-of-Model-12}, from which we conclude that $\{a_{32},a_{12}\}$ is a basis of edge parameters, corresponding to the edges $2\to 3$ and $2 \to 1$.    
Accordingly, we add an input at $2$ and an output at $3$ (an output already exists at $1$).  By Proposition~\ref{prop:matroid-alg-correct}, the resulting model is generically locally identifiable.
\end{example}

\begin{example}[$5$-compartment model, Example~\ref{ex:5-compartment-alg-3} continued]
\label{ex:5-comp-matroid}
We apply Algorithm~\ref{alg:onestep-matroid} to the $5$-compartment model on the left-hand side of Figure~\ref{figure:5comp}.  Recall that $In=\{1\}$, $Out=\{5\}$, and $Leak=\{1\}$.  From Example~\ref{example:5compwout}, we know 
that $\{a_{21},a_{54}\}$ is a basis of the matroid.  Using this choice of basis, the algorithm adds an output at 2 and an input at 4, and the resulting model is generically locally identifiable.  
\end{example}

\begin{example}[Model~\#14, Example~\ref{ex:model-14-apply-algor-updated} continued] 
We apply Algorithm~\ref{alg:onestep-matroid} to Model~\#14, in which $In=\{1\}$, $Out=\{1\}$, and $Leak=\{1,2\}$.
There are four edges, and 
recall
from Example~\ref{ex:model-14-continued-again} that  all $\binom{4}{2}$ pairs of edge parameters form a basis.
    We pick the basis $\{a_{21},a_{23}\}$. 
Thus, we add an input at $2$ and an output at $3$ (an output already exists at $1$) to make the model generically locally identifiable.   
%
\end{example}

In Example~\ref{ex:model-14-apply-algor-updated}, we achieve identifiability by adding one input and one output.  However, for the same model, we saw earlier in Example~\ref{ex:model-14-apply-algor-1} 
(or Example~\ref{ex:model-14-apply-algor-updated})
that we instead could have achieved identifiable by adding a single output (at compartment $2$) via Algorithm~\ref{alg:addinout} (or
Algorithm~\ref{alg:updatednaive}, respectively).  
Therefore, Model~\#14 is an example of a model in which 
Algorithms~\ref{alg:addinout} 
and~\ref{alg:updatednaive}
outperform Algorithm~\ref{alg:onestep-matroid}.

\section{Discussion} \label{sec:discussion}

This work presents four algorithms that 
can be used to turn an unidentifiable model to an identifiable one:

\begin{itemize}
    \item Algorithm~\ref{alg:addinout}: Path-based, add input and output for one unidentifiable edge
    \item Algorithm~\ref{alg:naive}: Add inputs and outputs for \uline{all} unidentifiable edges (naive approach)
    \item Algorithm~\ref{alg:updatednaive}: Add inputs and outputs for unidentifiable edges until model becomes identifiable
    \item Algorithm~\ref{alg:onestep-matroid}: Matroidal, add inputs and outputs for edges in a basis
\end{itemize}

\begin{table} [ht]  
    \centering

\begin{tabular} {c | c | c}
Model & Algorithm~\ref{alg:addinout} & Algorithm~\ref{alg:naive} \\ 
\hline
\hline
     Model \#12 & $Out^+=\{2,3\}$ & $In^+=\{2,3\}$, $Out^+=\{2,3\}$ \\
    %
     Model \# 14& $Out^+=\{2\}$ & $In^+=\{2,3\}$, $Out^+=\{2,3\}$ \\
    %
     5-compartment model &  $Out^+=\{2,3\}$ & $In^+=\{2,3,4,5\}$, $Out^+=\{1,2,3,4\}$ \\ 
\end{tabular}

\vspace{12pt}

\begin{tabular} {c | c | c}
Model 
& Algorithm~\ref{alg:updatednaive} & Algorithm~\ref{alg:onestep-matroid}\\
\hline
\hline
     Model \#12 
     & $In^+=\{2\}$, $Out^+=\{2,3\}$ & $In^+=\{2\}$, $Out^+=\{3\}$\\
     Model \# 14 
     & $Out^+=\{2\}$ & $In^+=\{2\}$, $Out^+=\{3\}$ \\
     5-compartment model 
     & $In^+=\{2\}$, $Out^+=\{2,3\}$ & $In^+=\{4\}$, $Out^+=\{2\}$ 
\end{tabular}
    \caption{For each model, 
    $In^+$ and $Out^+$ 
    are the sets of inputs and outputs added by each algorithm to make the model generically locally identifiable. In the case of Model~\#12 and the 5-compartment model, Algorithm~\ref{alg:addinout} is applied twice to achieve identifiability.  
    }
    \label{tab:additional}
\end{table}

Table~\ref{tab:additional} compares the sets of inputs and outputs added by each of the four algorithms, for our three main examples. Observe that
 the inputs and outputs added by
Algorithm~\ref{alg:updatednaive} form subsets of the respective sets of inputs and outputs added by Algorithm~\ref{alg:naive}.  This is because, by construction, Algorithm~\ref{alg:updatednaive} is an improvement over Algorithm~\ref{alg:naive} (assuming that the 
algorithms make the same choices of input and orderings of outgoing edges and directed paths of a model).  Indeed, as seen in Table~\ref{tab:additional}, Algorithm~\ref{alg:updatednaive} adds strictly fewer inputs and outputs to each model in comparison to Algorithm~\ref{alg:naive}.

We also see in Table~\ref{tab:additional} that, for two of the models (Model~\#12 and the 5-compartment model), Algorithms~\ref{alg:addinout} and~\ref{alg:onestep-matroid} add the fewest number of inputs and outputs.  
However, for the third model (Model~\#14), the fewest number of added inputs and outputs comes from Algorithms~\ref{alg:addinout} and~\ref{alg:updatednaive}.



For two of the models, namely, Model~\#12 and Model~\#14, we can achieve identifiability by adding only outputs (see Table~\ref{tab:additional}).  For these two models, the resulting output sets are, respectively, $\{1,2,3\}$ and $\{1,2\}$ (where we include the original output in compartment $1$). These sets match the unique minimal output sets for this model structure as computed by Norton~\cite[Table~1]{norton1982investigation}.  We note, however, that Norton was concerned with \uline{global} identifiability, while our algorithms only guarantee (at least) generic \uline{local} identifiability.

Our discussion on the optimality of our algorithms has thus far concerned only the number of inputs and outputs added to a model.  Another important consideration is runtime.  Let us give some high-level ideas here, without going into detail.
Algorithms~\ref{alg:naive} is generally the fastest, as it only needs to compute the set of unidentifiable parameters, and then adds inputs and outputs for each (although an issue could arise if there are many such parameters).
Algorithm~\ref{alg:updatednaive} is somewhat similar to performing multiple runs of Algorithm~\ref{alg:addinout}, in that a single edge is identified, and then the algorithm checks the discrepancy, and then these steps are repeated until the discrepancy is $0$.  Finally, Algorithm~\ref{alg:onestep-matroid},  like Algorithms~\ref{alg:naive}--\ref{alg:updatednaive},
has the advantage that identifiability can be achieved through a single run of the algorithm. 
However, Algorithm~\ref{alg:onestep-matroid} can be expensive, because it computes all bases of a matroid.  Thus, performing multiple runs of Algorithm~\ref{alg:addinout} to achieve identifiability could be faster for certain models.

In the future, we wish to have algorithms that add \textit{only} outputs (similar in spirit to Problem~\ref{prob:min-out-set}~\cite{anguelova2012minimal,joubert2018determining}) or \textit{only} inputs, but there are some obstructions.  For instance, we do not know whether we can always decrease the discrepancy of an unidentifiable model by adding a single output. Nevertheless, the theory developed in this article 
--
including the concept of discrepancy, the application of matroids, and 
the result that identifying all edge parameters is sufficient for identifying \uline{all} parameters
(Corollary~\ref{cor:leaks-for-free})
--
lays groundwork toward achieving future results in this direction.

\subsection*{Acknowledgments}
This project was supported by a SQuaRE (Structured Quartet Research Ensemble) at the American Institute of Mathematics (AIM), and the authors thank AIM for providing an excellent working environment. 
LDGP was partially supported by the National Science Foundation (DMS-2434704),  EG was supported by the National Science Foundation (DMS-2527518). AS was partially supported by the National Science Foundation (DMS-2533213)
and the Simons Foundation (through a Simons Fellowship in Mathematics).

\subsection*{AI disclosure.}
The authors used AI to assist in making figures and for no other purpose.

\bibliographystyle{plain}

\bibliography{bib}

\end{document}